\pdfoutput=1
\documentclass[reprint,amsmath,amssymb,aps,floatfix,pra,nofootinbib,superscriptaddress]{revtex4}

\usepackage[utf8]{inputenc}
\usepackage[T1]{fontenc}

\usepackage{xcolor}
\usepackage[colorlinks, allcolors={blue!50!black}]{hyperref}
\usepackage[noabbrev]{cleveref}
\crefalias{paragraph}{subsection}
\usepackage{multirow}

\makeatletter
\newcount\toc@n \newcount\toc@split \newif\iftocleft \newsavebox\tocrightbox
\def\toc@lvl@section{}\def\toc@lvl@subsection{}\def\toc@lvl@subsubsection{}
\newcommand\splittoc[1]{%
  \toc@split=#1\relax
  \let\orig@contentsline\contentsline
  \renewcommand\contentsline[4]{%
    \@ifundefined{toc@lvl@##1}{}{\global\advance\toc@n\@ne}%
    \ifnum\toc@n>\toc@split\relax\iftocleft\else\orig@contentsline{##1}{##2}{##3}{##4}\fi
    \else\iftocleft\orig@contentsline{##1}{##2}{##3}{##4}\fi\fi}%
  \section*{Contents}%
  \global\toc@n=0 \tocleftfalse
  \sbox\tocrightbox{\begin{minipage}[t]{0.45\textwidth}\small\linespread{1.15}\selectfont\@fileswfalse\@starttoc{toc}\end{minipage}}%
  \global\toc@n=0 \toclefttrue
  \noindent\begin{minipage}[t]{0.45\textwidth}\small\linespread{1.15}\selectfont\@starttoc{toc}\end{minipage}\hfill\usebox\tocrightbox
  \let\contentsline\orig@contentsline
  \par}
\makeatother

\usepackage[caption=false]{subfig}

\usepackage{amsmath}
\usepackage{mathtools}

\usepackage{array, makecell}
\usepackage{booktabs}
\usepackage{graphicx}
\usepackage{dcolumn}
\usepackage{bm}
\usepackage{braket}
\usepackage{physics}
\usepackage[normalem]{ulem}
\usepackage[expansion=false]{microtype}
\usepackage{comment}

\newcommand{\deq}{\coloneqq}
\DeclareMathOperator{\per}{per}
\DeclareMathOperator{\haf}{haf}

\newcommand{\cO}{\mathcal{O}}

\usepackage{titlesec}
\titleformat{\paragraph}
{\normalfont\normalsize\bfseries}{\theparagraph}{1em}{}
\titlespacing{\paragraph}
{0pt}{3.25ex plus 1ex minus .2ex}{1.5ex plus .2ex}

\newcommand{\ORCA}{ORCA Computing, London W2 6LA, United Kingdom}
\newcommand{\OQI}{Oxford Quantum Institute, Clarendon Laboratory, University of Oxford, Oxford OX1 3PU, United Kingdom}

\newcommand{\Fluminese}{Instituto de Física, Universidade Federal Fluminense, 24210-346 Niterói, Rio de Janeiro, Brazil}

\newcommand{\QATteam}{QAT team, DIENS, École normale supérieure, PSL University, CNRS, INRIA, 45 rue d'Ulm, Paris 75005, France}

\newcommand{\INL}{International Iberian Nanotechnology Laboratory (INL),
Av. Mestre José Veiga s/n, 4715-330 Braga, Portugal}

\newcommand{\Edinburgh}{School of Informatics, University of Edinburgh, 10 Crichton Street, Edinburgh, EH8 9AB, United Kingdom}

\newcommand{\TQ}{Terra Quantum AG, Kornhausstrasse 25, St.~Gallen, 9000, Switzerland}

\newcommand{\Inria}{Inria Paris, 48 rue Barrault, 75013 Paris, France}

\newcommand{\KAIST}{Department of Physics, Korea Advanced Institute of Science and Technology, Daejeon 34141, Korea}

\newcommand{\Montreal}{Department of Engineering Physics, École polytechnique de Montréal, Montréal, QC, H3T 1J4, Canada}

\newcommand{\Sapienza}{Dipartimento di Fisica, Sapienza Università di Roma, Piazzale Aldo Moro 5, I-00185 Roma, Italy}

\newcommand{\Sorbonne}{Laboratoire d’Informatique de Paris 6, CNRS, Sorbonne Université, Paris, France}

\newcommand{\Quandela}{Quandela, 7 rue Léonard de Vinci, 91300 Massy, France}

\newcommand{\Phasecraft}{Phasecraft Ltd, London W1T 4PW, UK}

\begin{document}

\title{Near-term quantum computing using photons: \\ boson sampling and emerging paradigms}

\author{Alexander Makarovskiy$^{*}$}
\affiliation{\ORCA}
\affiliation{\OQI}
\author{Daniel J. Brod}
\affiliation{\Fluminese}
\author{Ulysse Chabaud}
\affiliation{\QATteam}
\author{Ernesto F. Galvão}
\affiliation{\Fluminese}
\affiliation{\INL}
\author{Raúl García-Patrón}
\affiliation{\Edinburgh}
\affiliation{\Phasecraft}
\author{Léo Monbroussou}
\affiliation{\Edinburgh}
\affiliation{\TQ}
\author{Samo Novák}
\affiliation{\Inria}
\author{Changhun Oh}
\affiliation{\KAIST}
\author{Nicolás Quesada}
\affiliation{\Montreal}
\author{Fabio Sciarrino}
\affiliation{\Sapienza}
\author{Nicolò Spagnolo}
\affiliation{\Sapienza}
\author{Hugo Thomas}
\affiliation{\QATteam}
\affiliation{\Quandela}
\affiliation{\Sorbonne}
\author{Ian Walmsley}
\affiliation{\OQI}
\author{Alex E. Jones}
\affiliation{\ORCA}
\author{William R. Clements$^{\dagger}$}
\affiliation{\ORCA}

\begin{abstract}

Recent experimental progress has brought photonic quantum computing into a regime where large-scale implementations of the non-universal boson sampling model can arguably exceed state-of-the-art classical simulation for sampling tasks. However, translating this capability into useful applications has proved uneven, with some early proposals overtaken by classical methods while new directions continue to emerge. At the same time, improvements in adaptive and nonlinear photonic technologies are pushing near-term photonic computing beyond linear optics, into a regime between sampling and universal quantum computation, broadening the range of applications and opening new paths to practical quantum advantage. In this review, we cover the theory and experimental implementation of boson sampling with linear optics, together with the classical simulation and verification methods against which claims of quantum advantage have been tested. We also assess proposed applications in chemistry, machine learning, optimisation and graph theory. We then turn to the emerging paradigms of adaptive and nonlinear boson sampling, reviewing their simulation complexity, application potential and experimental progress, and how they provide routes towards universal, fault-tolerant photonic quantum computing. We conclude by discussing the lessons from over a decade of research into photonic boson sampling, and the open questions that remain as photonic systems scale through intermediate regimes towards universality.
\end{abstract}

\maketitle
{\renewcommand\thefootnote{}%
\footnotetext{$^{*}$Corresponding author: alexander.makarovskiy@physics.ox.ac.uk; \quad $^{\dagger}$wclements@orcacomputing.com}}

\enlargethispage{6\baselineskip}
\vspace*{-1.5\baselineskip}
\splittoc{19}
\newpage

\section{Introduction}

Quantum computing encompasses a variety of computational paradigms exploiting quantum mechanics to process information or execute algorithms in ways believed to be intractable for classical computers. The dominant framework is the qubit-based circuit model, where a universal set of quantum gates can be used to implement celebrated algorithms shown to yield substantial speedups in applications such as factoring and quantum simulation~\cite{shor1999polynomial, lloyd1996universal}. Recent years have seen the implementation of small-scale error-corrected qubit systems in hardware~\cite{bluvstein2025fault,google2025quantum}, but large-scale machines operating with thousands of logical qubits still appear to be some years away. This has motivated exploration of the potential for nearer-term, noisy intermediate-scale quantum (NISQ) computers to achieve speedups for special classes of problems~\cite{preskill2018quantum}.

Photons offer a distinctive set of advantages as carriers of quantum information. As particles with no mass or charge, they interact only weakly with their environment, so their quantum states remain coherent over long distances and at room temperature. The dominant source of noise is photon loss, where a photon is scattered or absorbed by the environment, rather than the dephasing and depolarising processes that affect matter-based qubits. Loss drives states towards the vacuum rather than towards a maximally mixed state, so outputs remain highly structured and can be easier to correct with suitable encodings. Photonic systems also operate at high repetition rates, and can use components from mature integrated-photonics and telecommunications technologies~\cite{o2007optical,o2009photonic}. Encoding information in temporal as well as spatial modes allows for the number of modes to be increased with runtime, without a matching growth in hardware. These properties have motivated modular and networked architectures for fault-tolerant photonic quantum computing~\cite{bartolucci_fusion-based_2023,aghaee_rad_scaling_2025}.

In the near term, however, photonics follows a markedly different trajectory from other platforms. Photons are capable of supporting qubit-based algorithms~\cite{knill2001scheme,o2007optical}, but since photons interact only weakly with each other, entangling operations between them either succeed only probabilistically or require optical nonlinearities that remain challenging to implement experimentally~\cite{chang2014quantum,kala2025opportunities}. The measurement-based approaches adopted to accommodate this and optical losses in a scalable manner currently deliver far fewer qubits than other quantum computing platforms~\cite{aghaee_rad_scaling_2025, maring_versatile_2024}. Present-day photonic hardware is instead naturally suited to an alternative computational paradigm known as boson sampling. This is a family of protocols that directly leverage the bosonic interference of photons, rather than using them to encode qubits. Boson sampling involves preparing a quantum state of light, manipulating it using optical circuitry, and detecting photons across optical modes. Although not believed to be universal for quantum computation, complexity-theoretic arguments suggest that sampling from the corresponding output distribution is classically intractable~\cite{aaronson2011computational}.

The demonstration of quantum advantage, where a quantum system outperforms a classical system in some task, represents a key milestone for any quantum computing platform. Boson sampling's relatively straightforward hardware requirements and well-supported complexity arguments meant that its photonic implementations were among the first experiments to claim quantum advantage~\cite{Jiuzhang1,madsen2022quantum}. Technological advances such as more efficient photon sources and detectors have enabled increasingly large-scale boson sampling demonstrations. However, at the same time, classical algorithms have been developed that exploit experimental imperfections to increase the size of systems that can be classically simulated~\cite{bulmer2022boundary,oh2024classical,dodd2025,martinez2023classical}. This has led to an ongoing interplay between hardware demonstrations and theory, with claims of advantage continually measured against improving classical benchmarks.

The ability to leverage the quantum advantage of near-term systems for applications would significantly accelerate the impact of quantum computers. Boson sampling was initially framed as a complexity-theoretic milestone, but connections have been made to a range of problems including molecular dynamics~\cite{huh2015boson,huh2017vibronic}, graph theory~\cite{arrazola2018using}, and machine learning methods~\cite{cimini2025large, gan2022fock}. Progress has been uneven: some early proposals have since been matched by efficient classical algorithms, while other directions are still emerging. There is much ongoing work to identify novel potential applications and also to assess where boson sampling can deliver a robust and scalable quantum advantage.

Looking ahead, near-term photonic systems are beginning to incorporate technologies beyond passive linear optics, such as adaptive feedforward and optical nonlinearities~\cite{rodari_beyond_2026, yu2026, hoch_quantum_2025}. Adaptive circuits feed measurement outcomes forward to modify subsequent operations, while nonlinear elements implement transformations that depend nonlinearly on photon number; the incorporation of either provides a route to elevating near-term regimes to universal photonic quantum computation~\cite{rodari_beyond_2026,spagnolo2023nonlinear}. Even short of universality, incorporating these technologies has the potential to broaden the scope of applications and increase the scale and robustness of quantum advantage in near-term regimes. While progress towards fault-tolerant systems continues, near-term quantum computing using photons is a strong candidate for exploring how quantum advantage can be leveraged for applications, potentially significantly shortening the time to impact of quantum computing technologies.

In this review, we begin with the linear-optical model of boson sampling by which quantum advantage with photonics was first claimed, then move to the adaptive and nonlinear extensions that promise to broaden its range of applications and carry it towards universality. At each stage, we provide critical assessments of the application potential of these regimes, and the present theoretical understanding of the prospects for practical quantum advantage claims. Previous reviews have concentrated on the standard boson sampling paradigm and its experimental implementation~\cite{brod2019experimentsreview,hangleiter2023computational,oh2025recent}. In this work we emphasise photonics as a computational platform, and chart the exploration of its capabilities beyond boson sampling into the emerging adaptive and nonlinear regimes.

We begin in \cref{sec:Linear_Boson_Sampling} with the introduction of the single-photon and Gaussian variants of boson sampling, including the mathematical formalism and complexity arguments supporting their hardness. In \cref{sec:current-state}, we review the leading photonic implementations of boson sampling to date, with particular focus on experiments that have claimed quantum advantage, and the motivation behind their design. We then discuss classical simulation and verification methods, charting how algorithmic developments and experimental demonstrations have repeatedly redrawn the boundary for quantum advantage. Finally, we review the major application areas of the platform, both those with nascent potential, and those where initial optimism has been tempered by efficient classical alternatives.

\Cref{sec:future-paradigms} considers the two emerging routes beyond linear boson sampling: adaptive feedforward operations and direct optical nonlinearities. For each, we collate what is known about the simulation complexity, application potential, and state of experimental progress, highlighting challenges for scaling and gaps in theoretical understanding, before describing how these paradigms provide routes to universal and fault-tolerant photonic quantum computing. \Cref{sec:lessons} concludes with a perspective on the lessons from over a decade of research into photonic boson sampling, and identifies key open questions and promising directions for the field, as photonic systems scale towards universality.

\section{Linear boson sampling}\label{sec:Linear_Boson_Sampling}

Boson sampling was introduced by Aaronson and Arkhipov as a proposal for demonstrating a quantum computational advantage with comparatively simple linear-optical hardware~\cite{aaronson2011computational}. In its original form, the model considers indistinguishable single photons injected into $n$ distinct input modes of an $m$-mode interferometer built from passive components: beam splitters, which interfere light between two modes, and phase shifters, which apply a phase to the light in a single mode. Photons do not directly interact in the interferometer, but their indistinguishability gives rise to interference effects, producing an output with correlations and entanglement between modes. This is followed by photon detection at the output. The resulting output probabilities are governed by classically hard to compute quantities, which underpins the complexity-theoretic evidence that classical simulation of this sampling process becomes intractable as the system size grows. This model has both clear appeal and limitations: it relies on relatively simple linear-optical components, but the computation is restricted to the set of state transformations described by passive optical interference, so the model is not believed to be universal for quantum computation.

The first laboratory demonstrations soon followed the initial proposal, using small numbers of photons in bulk and integrated photonic interferometers to validate multi-photon interference and the characteristic sampling statistics~\cite{broome_photonic_2013,spring2013boson,tillmann2013experimental,crespi2013integrated}. Motivated by the difficulty of scaling deterministic single-photon sources and number-resolving detection, a number of extensions were proposed that preserve the basic `interfere-then-measure' structure while modifying the input state and measurement model. These include scattershot boson sampling with many probabilistic sources~\cite{lund2014boson,aaronson2013blog}, and Gaussian boson sampling, where squeezed-light sources with a non-deterministic number of photons are used~\cite{hamilton2017} (see \cref{fig:linear_boson_sampling_variants}). These extensions allowed a number of subsequent experiments to reach a scale where an advantage over classical simulation could be claimed~\cite{Jiuzhang1,madsen2022quantum,liu2026gaussian}.

We refer to this family of models that evolve photonic states through passive linear optics as  \emph{linear boson sampling}, in contrast to adaptive and nonlinear paradigms which we cover in \cref{sec:future-paradigms}. In the next sections, we describe some of the leading variants of linear boson sampling. We cover the underlying mathematical formalism, their relative theoretical strengths and weaknesses, and the justification for why these are hard to simulate classically.

\subsection{Single-photon boson sampling}
In Aaronson and Arkhipov's original proposal, $n$ indistinguishable single photons are each injected into distinct input ports of a passive linear-optical interferometer consisting of $m \gg n$ optical modes. We refer to this model as \emph{single-photon boson sampling} (SPBS) to distinguish it from later variants. It is also known as Fock boson sampling, or simply boson sampling.

Boson sampling considers linear transformations between modes. Each mode $i$ has an associated photon creation operator $a_i^\dagger$, which adds a single photon to that mode. The interferometer acts linearly on these operators, implementing a unitary transformation $U \in \mathbb{C}^{m \times m}$ that maps each input creation operator to a superposition over the output modes, $a_i^\dagger \to \sum_{j=1}^{m} U_{ji}\, a_j^\dagger$. Such linear-optical transformations reach only a small subset of all possible unitary transformations of the $\binom{n+m-1}{m-1}$-dimensional Hilbert space of $n$ photons in $m$ modes. Physically, the interferometer $U$ can be implemented as a mesh of parameterisable \textit{beam splitters}: two-mode elements, each combining a beam splitter with a phase shifter, which can apply any $2\times2$ unitary,
interfering the light in the two modes (\cref{fig:linear_boson_sampling_variants}c). 

A mesh of such beam splitters can implement
any $m\times m$ unitary transformation~\cite{reck_Experimentalrealizationany_1994}. Formally, an input state with one photon in each of the modes
$s = (s_1, \ldots, s_n)$ evolves to a superposition over $n$-photon output
configurations $t = (t_1, \ldots, t_m)$, where $t_i$ is the number of photons in output mode $i$, so $\sum_i t_i = n$. The probability of measuring a particular output pattern $t$ is
\begin{equation}
    \label{eq:spbs-probability}
    \Pr(t \mid s, U) = \frac{|\per U_{s,t}|^2}{\prod_i t_i!},
\end{equation}
where $U_{s,t}$ denotes the $n \times n$ matrix formed from the columns of $U$ indexed by $s$ and the rows corresponding to the occupied output modes, with row $i$ repeated $t_i$ times (see \cref{fig:linear_boson_sampling_variants}a). The symbol $\per$ denotes the matrix permanent, which is described below. The task is then to draw samples from this output distribution, rather than to compute any individual probability exactly.

The permanent of an $n \times n$ matrix $M$ is defined as follows ~\cite{minc_Permanents_1984}:
\begin{equation}
  \label{eq:permanent-definition}
  \per M \deq \sum_{\sigma \in S_n} \prod_{i=1}^n M_{i, \sigma(i)},
\end{equation}
where $S_n$ is the set of all permutations of $\{1, \ldots, n\}$. The permanent has been studied algebraically in the linear-optical context in~\cite{scheel_Permanentslinearoptical_2004}, and admits a natural physical interpretation as a sum over all indistinguishable paths of (possibly different) amplitudes, by which the $n$ input photons can reach the detected output
modes~\cite{tichy_Manyparticleinterferencemanyboson_2012,tichy_Samplingpartiallydistinguishable_2015}.

Computing the permanent is \textsf{\#P}-hard: as hard as counting the number of solutions to any \textsf{NP} problem~\cite{valiant_complexitycomputingpermanent_1979}. Aaronson and Arkhipov used this to show that a classical algorithm sampling exactly from the boson sampling distribution in polynomial time would collapse the polynomial hierarchy, a generalisation of \textsf{P} and \textsf{NP} whose collapse is widely believed not to occur~\cite{aaronson2011computational}. 
Since experiments inevitably sample with some error, the hardness argument was extended to approximate sampling, resting on three further properties. The first is \emph{hiding}: when $U$ is chosen uniformly at random (Haar-random) and there are many more modes than photons, the submatrix for a fixed collision-free outcome looks like a matrix with independent complex Gaussian entries. The second, the \emph{Permanent-of-Gaussians Conjecture}, states that estimating such permanents remains \textsf{\#P}-hard on average. The third, the \emph{Permanent Anti-Concentration Conjecture}, states that these permanents are rarely much smaller than typical, so the output distribution is spread over exponentially many outcomes.

Subsequent work has strengthened many of these claims. Average-case hardness has been shown almost to the precision required~\cite{bouland2025exponential}, recent work claims proofs of both a weak~\cite{meng2026weak} and full~\cite{koehler2026anticoncentration} anticoncentration result, and these conjectures have also been extended to experimentally relevant regimes with higher concentrations of photons~\cite{kolarovszki2026general, bouland2026complexity, mhiri_boson_2026}. 

Despite its strong theoretical foundations, SPBS can be difficult to scale in practice beyond a few photons. Building deterministic single-photon sources is challenging, and compensating for photons lost in the circuit by postselecting on outcomes where all of them are detected is not scalable as the probability of detecting all $n$ photons decays exponentially with $n$ under lossy conditions. We discuss how photon loss and other imperfections affect the hardness of boson sampling in \cref{sec:approximating-imperfect-experiments}. Scattershot boson sampling was also proposed~\cite{lund2014boson,aaronson2013blog}, which allowed non-deterministic photon sources to be used by heralding which of many sources produced a photon, and was used in the first experimental demonstrations~\cite{bentivegna_experimental_2015,zhong_scattershot_2018}. However, current large-scale experiments are dominated by Gaussian boson sampling, proposed in~\cite{hamilton2017}, which we review next.

\subsection{Gaussian boson sampling}\label{sec:GBS}
While single-photon states were first considered for the task of boson sampling, there are other states of light that can be generated with relative ease, become entangled when mixed in an interferometer, and lead to distributions that are hard to sample from using classical computers. A particularly relevant class is that of \textit{Gaussian states}: states whose phase-space representation, introduced below, is a Gaussian function. Boson sampling using such states is referred to as Gaussian boson sampling (GBS). Among these, the simplest non-classical states to prepare are squeezed states, characterised by a squeezing parameter $r \in \mathbb{R}$.

\begin{figure}[h!]
    \centering
    \includegraphics[width=0.95\linewidth]{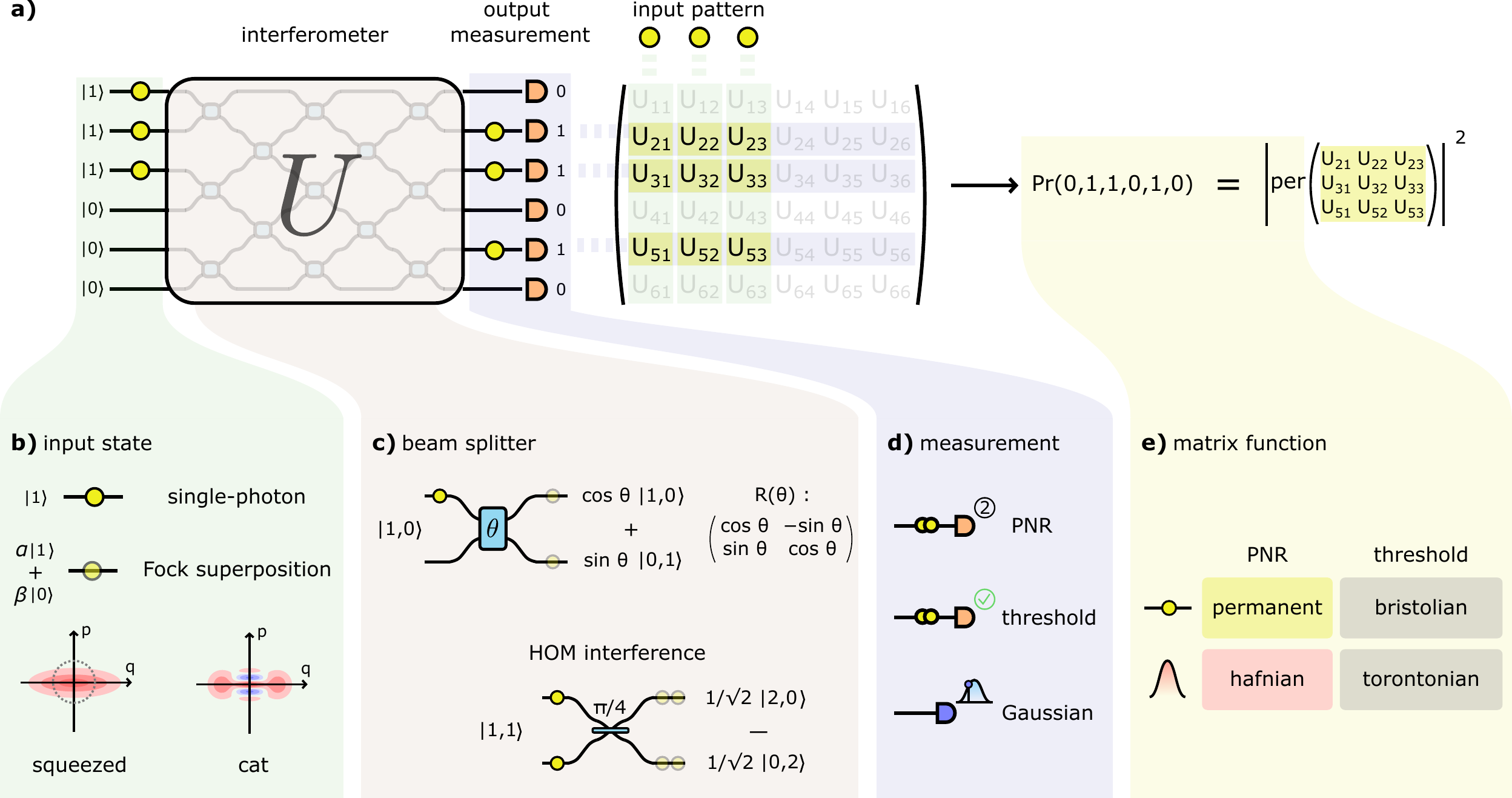}
    \caption{\textbf{Boson sampling from photon interference.}
    \textbf{a)} Single-photon boson sampling. Indistinguishable photons evolved through an interferometer produce output patterns with probabilities proportional to squared permanents of submatrices of the unitary transform implemented. The submatrices are constructed by selecting the rows corresponding to the output pattern, and the columns corresponding to the input pattern. Panels b)--e) expand on the correspondingly shaded elements of a), showing how each can be varied.
    \textbf{b)} Input states. Besides single photons, other input states can be employed for boson sampling. In phase space, we illustrate squeezed states, whose Gaussian quadrature distribution is squeezed from the vacuum circle (dashed) into an ellipse. Input states with non-Gaussian Wigner functions have also been considered in the literature, such as cat states, whose Wigner function takes negative values.
    \textbf{c)} A single parameterisable beam splitter implements a $2\times2$ linear transform $R(\theta)$, evolving a single-photon into a superposition. A balanced (50:50) beam splitter, set to $\theta = \pi/4$, produces the prototypical example of photonic interference, the Hong--Ou--Mandel effect: when two indistinguishable photons enter one in each input, the amplitudes for them to leave through different outputs cancel exactly, so a superposition is produced of both always exiting together~\cite{hong1987measurement}.
    \textbf{d)} Detection schemes. Photon-number-resolving (PNR) detectors count the photons in each mode, threshold detectors register only whether one or more photons are present, and Gaussian measurements, such as homodyne or heterodyne detection, measure field quadratures.
    \textbf{e)} Different choices of input state and detection scheme correspond to different matrix functions that define the output distribution. While the original proposal linked complexity to permanents, the most prominent experimental variant, Gaussian boson sampling with squeezed states, has output probabilities proportional to squared hafnians. Threshold detection replaces the permanent with the bristolian, and the hafnian with the torontonian.}
    \label{fig:linear_boson_sampling_variants}
\end{figure}

Gaussian states have a simple description in phase space: the space of the position- and momentum-like quadratures $q$ and $p$ of the electromagnetic field. Here, an optical quantum state is represented by its Wigner function $W(q,p)$, a quasi-probability distribution: it behaves like a joint probability distribution over $q$ and $p$, but can take negative values for some states~\cite{weedbrook2012gaussian}. The Wigner function of the vacuum is a symmetric Gaussian centred at the origin, with covariance matrix equal to the identity. The squeezing operation gets its name as its action deforms this circle into an ellipse (\cref{fig:linear_boson_sampling_variants}b),
\begin{equation}
    \label{eq:squeezed-wigner}
    W(q,p) = \frac{1}{2\pi} \exp\!\left( -\frac{e^{-2r}q^{2}}{2} - \frac{e^{2r}p^{2}}{2} \right).
\end{equation}
The noise in the $p$ quadrature is thus reduced below the vacuum level by a factor $e^{-2r}$, at the cost of a corresponding increase in the noise of $q$. Since its Wigner function is a Gaussian distribution, a Gaussian state is fully specified by that distribution's mean and covariance matrix; for a squeezed state, these are zero and $\mathrm{diag}(e^{2r}, e^{-2r})$. Applying a phase shift rotates the squeezed-state ellipse in phase space, changing which quadrature is squeezed, and more generally passive linear optics always acts linearly on phase space, so Gaussian states remain Gaussian. The quadrature operators can be expressed in terms of the photon creation and annihilation operators; in this picture, a squeezed state is written in the photon-number (Fock) basis as a superposition
\begin{equation}
    \label{eq:squeezed-fock}
    |\psi_r\rangle = S(r)|0\rangle = \frac{1}{\sqrt{\cosh r}} \sum_{k=0}^{\infty} (\tanh r)^k \frac{\sqrt{(2k)!}}{2^k k!} |2k\rangle,
\end{equation}
where $S(r)$ is the squeezing operator.

Summing over this distribution gives the mean photon number of a single-mode squeezed state, $\langle n \rangle = \sinh^2 r$. Note that only even photon numbers appear. Experimentally, squeezed states are readily produced by sending a strong laser pump into a nonlinear material, which converts pump photons into pairs of photons. Importantly for boson sampling, squeezed light is non-classical: it reduces quadrature noise beyond what any classical light can achieve, meaning that photon-number sampling after its linear transformation cannot in general be simulated efficiently~\cite{rahimi-keshari2016}.

When $m$ squeezed states with squeezing parameters $r_1,\ldots, r_m$ are mixed in an $m$-mode interferometer characterised by a unitary matrix $U \in \mathbb{C}^{m\times m}$, the probability of obtaining a particular photon-number output $t=(t_1,\ldots,t_m)$ is
\begin{align}\label{eq:gbs-probability}
\Pr(t \mid r, U) = \frac{\left| \haf (A_{t,t})\right|^2}{\prod_{i=1}^m t_i!\cosh r_i}.
\end{align}
Here $A = U [\oplus_{i=1}^m \tanh r_i] U^T = A^T$, and the notation $A_{t,t}$ indicates the matrix obtained by repeating row $i$ and column $i$ a total of $t_i$ times. In the case where $t_i=0$, the $i$th row and column are removed. \Cref{eq:gbs-probability} closely mirrors its single-photon counterpart, \cref{eq:spbs-probability}: the output probability is again the squared modulus of a matrix function of a submatrix selected by the output pattern, with the permanent of $U_{s,t}$ replaced by the hafnian of $A_{t,t}$. The hafnian is computed as follows:
\begin{align}
\haf(A) \deq \sum_{Z \in \text{PMP}(n)} \prod_{(i,j)\in Z} A_{i,j},
\end{align}
where $\text{PMP}(n)$ is the set of perfect matchings of the set $[n] \deq \{ 1,\ldots,n \}$, i.e., the set of all partitions of $[n]$ into subsets of size 2. Whereas each term of the permanent pairs every row with a distinct column, each term of the hafnian pairs the indices of $A$ among themselves. The hafnian is therefore a generalisation of the permanent, which is recovered when the indices split into two groups and every pair must contain one index from each. This connection is formalised by the following identity:
\begin{align}
\haf \begin{pmatrix}
0 & B \\
B^T & 0
\end{pmatrix} = \per B.
\end{align}
Note in particular that a fast algorithm for calculating hafnians of arbitrary matrices would automatically yield a fast algorithm for calculating permanents. Indeed, the fastest known algorithms for hafnians~\cite{bjorklund2012counting} match those for permanents~\cite{ryser1963combinatorial} up to polynomial prefactors.

The hardness results for single-photon boson sampling were extended to the Gaussian regime: efficient approximate sampling from \cref{eq:gbs-probability} would again collapse the polynomial hierarchy~\cite{hamilton2017}. This result rests on analogous hiding, anticoncentration and average-case hardness properties, with hafnians in place of permanents. Average-case hardness of computing GBS output probabilities has since been established~\cite{deshpande_quantum_2021}, and the arguments extended by encoding arbitrary adjacency matrices in a Gaussian state~\cite{grier2022}. Most recently, the hiding property has been proven~\cite{shou2026proof,shou2026proof_arbitrary}, and weaker forms of anticoncentration have been established in certain regimes~\cite{ehrenberg2025transition}.

\subsection{Other input states and measurements}
\label{sec: Other Input States and Measurements}

Beyond single photons~\cite{aaronson2011computational} and Gaussian states~\cite{lund2014boson,hamilton2017}, several other variants of boson sampling have been introduced over the years by varying the choice of input states and/or measurements. The motivation behind these alternative models comes from wanting to investigate which combinations of quantum state and measurement can lead to a potential advantage, especially where some choices of state or measurement are more experimentally viable. A guiding principle is that some non-Gaussian element is required: linear optics keeps Gaussian states Gaussian, so if a Gaussian output state is measured with homodyne detection (measuring a field quadrature such as $q$ or $p$), the whole process can be simulated efficiently by sampling a Gaussian distribution~\cite{bartlett2002efficient}. GBS goes beyond this by measuring photon numbers, a non-Gaussian measurement, while in single-photon boson sampling both the Fock input states and the measurement are non-Gaussian. Conversely, non-Gaussian input states can be paired with Gaussian measurements such as homodyne or heterodyne detection, the latter measuring both quadratures simultaneously at the unavoidable cost of added noise due to the Heisenberg uncertainty principle~\cite{Lund2017,ChakhmakhchyanCerf2017,Chabaud2017}. Non-Gaussianity is necessary but not sufficient, however, since classical input light remains easy to simulate even with photon counting~\cite{rahimi-keshari2016}.

Other input states that have been considered include finite superpositions of Fock states~\cite{Renema2020,HamiltonJex2024}, cat states~\cite{Rohde2015Cat,Chabaud2022Cat}, and photon-added Gaussian states~\cite{Olson2015,Seshadreesan2015,Chabaud2017}, among others~\cite{barkhofen_driven_2017,Tamma2021,Thekkadath2022,Li2025,Bianchi2025}. Aaronson and Arkhipov's original proposal rested on two photons rarely sharing an output mode, so threshold detection determining only whether one or more photons were present was sufficient~\cite{aaronson2011computational}. Experiments often produce far higher concentrations of photons, so photon-number-resolving (PNR) detectors became commonplace to derive more accurate readings~\cite{Jiuzhang3,Bressanini2024K}. Each combination of input state and detection scheme gives rise to its own matrix function governing the output probabilities: threshold detection, for example, replaces the hafnian~\cite{hamilton2017,Kruse2019} with the torontonian for Gaussian states~\cite{Quesada2018}, and the permanent with the bristolian for Fock states~\cite{Bulmer2022, go2026threshold}. The strength of evidence for the classical hardness of these different regimes varies substantially between different models.

\section{Current state of linear boson sampling}
\label{sec:current-state}
In the following sections, we review the current state of linear boson sampling. We first survey leading experimental implementations (\cref{sec:experiments}), then classical simulation methods against which claims of advantage are tested (\cref{sec:simulation_methods}), and the methods developed to verify experimental output (\cref{sec:verification}). Finally, we review the various application proposals developed for boson sampling (\cref{sec:applications}).

\subsection{Experiments}
\label{sec:experiments}
Aaronson and Arkhipov's original proposal for boson sampling comprises just three modules -- photon sources, linear interferometry, and detectors -- and so allows for demonstrations of quantum advantage with relatively modest component counts. The experimental effort that followed produced a variety of small-sized boson sampling experiments~\cite{spring2013boson,spagnolo2014experimental,broome_photonic_2013,tillmann2013experimental}. These mainly used spontaneous parametric down-conversion (SPDC) in nonlinear crystals to generate identical photons, integrated waveguide architectures to evolve the state, and single-photon detection achieved by silicon avalanche photodiodes. However, experimental challenges in producing identical single-photon states meant that experiments struggled to scale beyond the 5-photon count. Early boson sampling experiments up to 2019 and experimental challenges of the time are reviewed in detail in~\cite{brod2019experimentsreview}.

In this section we review recent experiments focusing on those after 2019, especially those implementing novel architectures or claiming quantum advantage. We group experiments according to the domain of the linear interferometer that was implemented: spatial, temporal, or a hybrid of the two. \Cref{tab:experiments} summarises the experiments discussed.

\begin{figure}[h]
    \centering
    \includegraphics[width=1\textwidth]{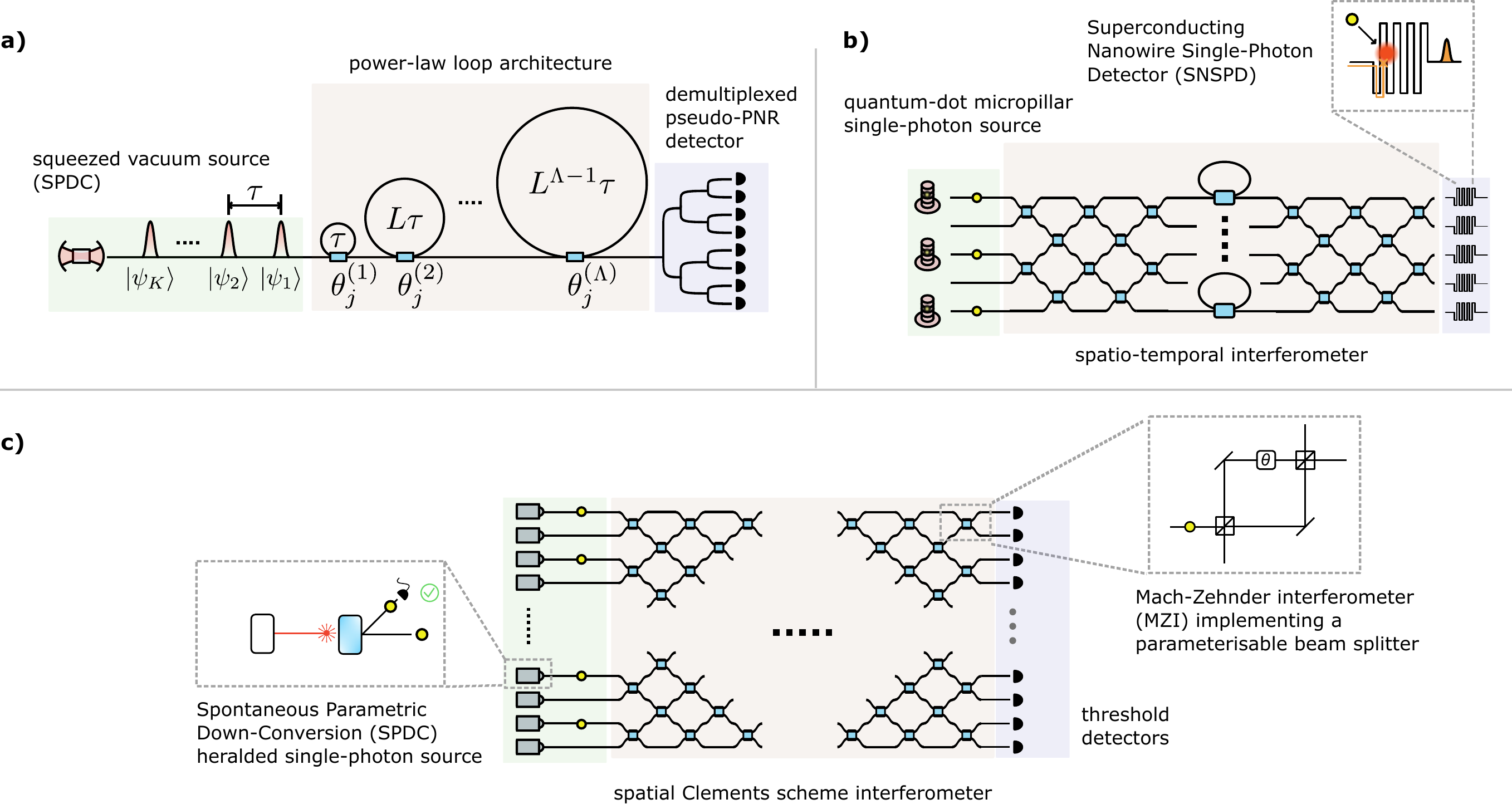}
    \caption{\textbf{Experimental architectures.} We illustrate different experimental architectures for boson sampling, with differing photon sources (green), interferometer schemes (beige) and photon detectors (blue). \textbf{a)} Squeezed states are evolved through beam splitters connected to optical delay lines, representative of Borealis~\cite{madsen2022quantum}. The output is demultiplexed to threshold detectors measuring pseudo-photon-number resolution at the output, as in Jiuzhang 3.0~\cite{Jiuzhang3}. \textbf{b)} Quantum dot micropillars generate single photons, which are evolved through spatial beam splitter networks alongside optical delay lines. Superconducting nanowire single-photon detectors (SNSPDs) measure output states. Jiuzhang 4.0 uses such a hybrid architecture, but with squeezed-light sources~\cite{liu2026gaussian}. \textbf{c)} SPDC sources herald the generation of single photons. A spatial block architecture of beam splitters, often in the form of a photonic integrated chip (PIC), evolves input photons through a programmable linear-optical transformation. Threshold detectors (generally single-photon avalanche diodes  (SPADs) in early experiments) resolve photon occupancy. Many early experimental implementations of boson sampling follow such a scheme~\cite{brod2019experimentsreview}.}
    \label{fig:Experiments}
\end{figure}

\subsubsection{Spatial domain}
Spatially encoded photonic schemes, in which photons traverse a free-space or integrated beam splitter mesh connecting distinct spatial modes, were the dominant experimental paradigm through the early demonstrations of boson sampling. Spatial schemes remain the platform of choice for some of the highest-detection-count experiments to date. \Cref{fig:Experiments}c illustrates a prototypical spatial boson sampler.

\begin{figure}[h]
    \hspace*{-1cm}
    \centering
     \includegraphics[width=1\textwidth]{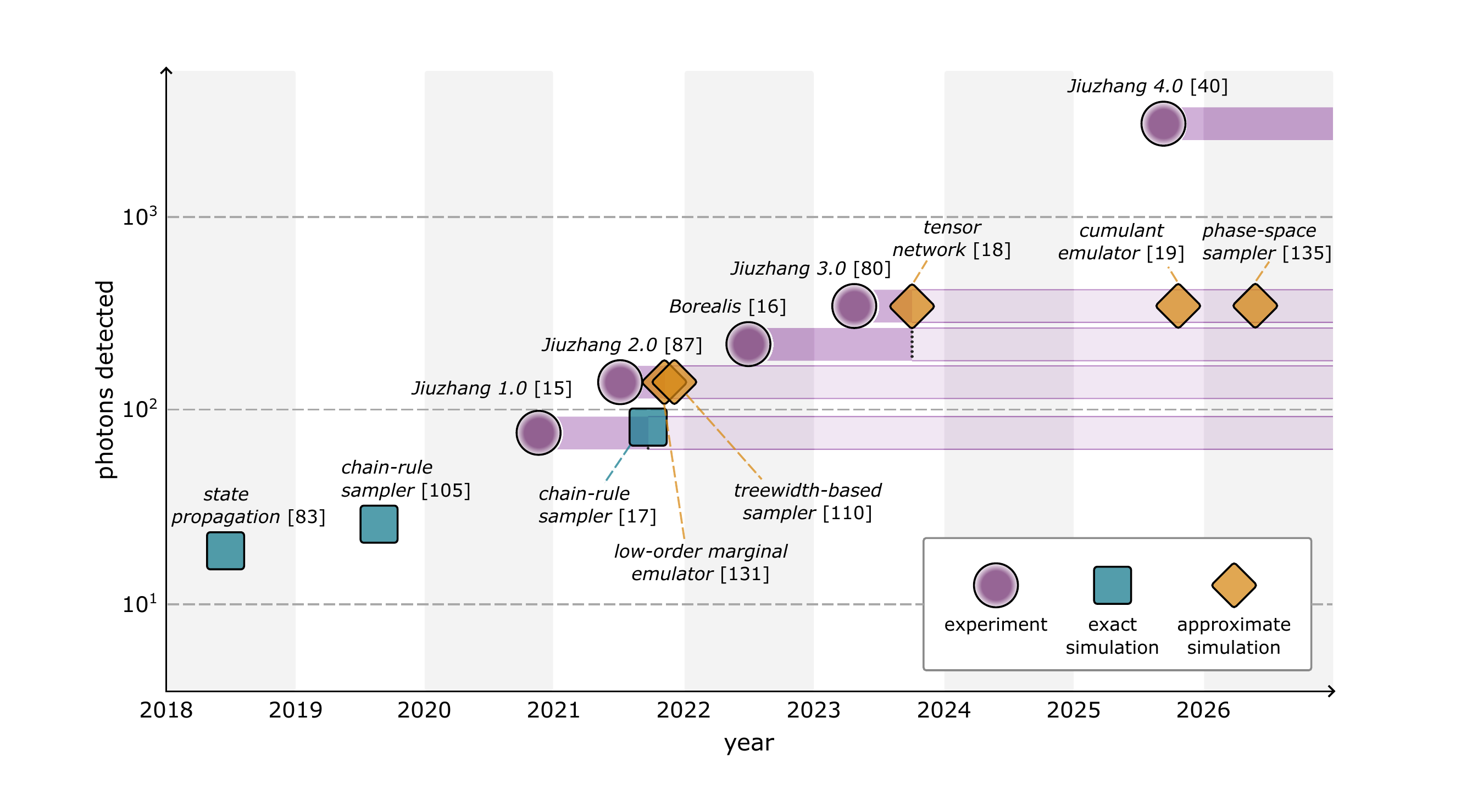}
    \caption{\textbf{Quantum advantage claims and classical simulations.} Timeline of claims of quantum advantage in boson sampling, and of classical simulation methods purported to have challenged them. Experiments (circles) are plotted by the maximum number of photons detected in a single sample, with shaded bars illustrating each experiment's quantum advantage claim, lightening once a simulator challenges it. We distinguish between exact simulation methods (squares), which sample from the ideal boson sampling distribution, and approximate methods (diamonds), which exploit experimental imperfections to produce samples closer to the experiment's ground-truth distribution than the experiment's own samples (see \cref{sec:verification}). We note that the vertical axis is logarithmic: experiments have grown rapidly in scale, with recent implementations reaching thousands of photons detected per sample. However, photon number alone does not determine classical hardness, which also depends on loss, photon distinguishability, and interferometer connectivity. Refer to tables \ref{tab:experiments} and \ref{tab:simulation} for a more precise overview of the specifications of recent experiments and simulation methods.}
    \label{fig:System Scaling}
\end{figure}

The largest-scale recent demonstrations of spatially encoded boson sampling are the Jiuzhang series developed by a team at the University of Science and Technology of China (USTC). The first in the series, Jiuzhang 1.0~\cite{Jiuzhang1}, generated squeezed states from an array of SPDC sources and injected them into a fixed 100-mode bulk optics spatial interferometer, with threshold detectors at the output. Up to 76 photons were detected in a single sample, and the experiment made the first claim of quantum computational advantage with a photonic processor. A key limitation was the absence of any programmability: the interferometer parameters were fixed by construction. Jiuzhang 2.0~\cite{Jiuzhang2} partially addressed the programmability deficit by allowing the phase of each squeezed-light source to be programmed. It also switched from spontaneous to stimulated squeezed-light generation, roughly tripling source brightness. Through a 144-mode spatial interferometer, the device detected up to 113 photons in a single sample. A subsequent upgrade to Jiuzhang 3.0~\cite{Jiuzhang3} introduced pseudo-photon-number-resolving (pseudo-PNR) detection by time-multiplexing each spatial output into a binary tree of threshold detectors (see \cref{fig:Experiments}a). This allowed the number of photons per mode to be partially resolved rather than registered as zero or nonzero, substantially expanding the photon-count statistics accessible from the device and pushing the detected photon number to 255. Although the first three Jiuzhang experiments each claimed quantum computational advantage, subsequent classical simulation and spoofing methods put these claims into question: the photon loss rates characteristic of present-day spatial photonic hardware proved sufficient for efficient classical approximation (see \cref{sec:approximating-imperfect-experiments}). We illustrate the progression of classical simulation and spoofing methods with respect to claims of quantum advantage in \cref{fig:System Scaling}.

For the purpose of claiming advantage in a sampling task, the restricted class of unitary transformations available to Jiuzhang was sufficient. However, applications of boson sampling usually require the ability to implement an arbitrary unitary transformation, which can be done with a sufficiently large beam splitter mesh~\cite{reck_Experimentalrealizationany_1994,clements_Optimaldesignuniversal_2016,bell_further_2021}. Notable recent demonstrations of boson sampling with programmable circuits include the X8 chip~\cite{arrazola2021quantum} and the Ascella platform~\cite{maring_versatile_2024}. In contrast to the fixed bulk interferometers of the Jiuzhang series, these experiments implemented programmable beam splitter meshes on chip with thermo-optic phase shifters. X8 generates squeezed light via spontaneous four-wave mixing, while Ascella instead uses a deterministic quantum-dot single-photon source. The programmability of these systems meant they could demonstrate a range of applications including a variational quantum eigensolver, calculating molecular vibronic spectra and graph similarity, which we discuss further in sections \ref{sec: chemistry applications} and \ref{sec: Graph Theory Applications}. A drawback of this approach is that implementing a universal $m$-mode circuit requires a quadratically scaling number of beam splitters and a linearly scaling number of light sources, making large-scale demonstrations challenging. An alternative approach involves using a reconfigurable, continuously coupled waveguide array in a 3-dimensional configuration, whose adoption for the implementation of boson sampling instances has been recently reported~\cite{hoch_reconfigurable_2022,dimicco_boson_2026}.

\subsubsection{Time domain}
\label{sec:time-domain}

The high component cost of implementing arbitrary linear-optical transformations in spatially encoded circuits motivated the development of time-domain boson sampling. A loop-based architecture was first proposed in~\cite{motes2014scalable}, showing that a single recirculating fibre loop with a dynamically controlled beam splitter implements a restricted class of linear-optical circuits. This work further proposed a two-loop nested variant, with a short inner loop embedded inside a longer outer loop controlling the number of recirculations, which can implement arbitrary linear-optical transformations. A key scalability advantage of temporally encoded circuits is that they can operate on an arbitrary number of modes by running the experiment for more time intervals, with no increase in the physical component count. This is limited in practice by each round trip in the loop compounding the chance photons are lost to the environment.

A first experimental realisation of time-bin boson sampling came in 2017~\cite{HeTBI2017}, using a single quantum-dot micropillar single-photon source and the compact universal loop architecture described above. Interference of up to 4 photons in 8 modes was demonstrated. More recently, the Babbage experiment used the recirculating-loop architecture with Gaussian input states to implement arbitrary linear unitary transforms -- this universal programmability allowed it to encode graphs for network analysis applications~\cite{yu2025topological}. However, the susceptibility of this universal architecture to photon loss as circuit depth grows makes scaling it challenging~\cite{motes2015implementing}.

A high-dimensional GBS architecture proposed in~\cite{deshpande_quantum_2021} passes input photonic states sequentially through multiple loops of differing delay lengths, rather than through a single recirculating loop (\cref{fig:Experiments}a). This limits the number of components any photon passes through, allowing the probability of the photon being lost to the environment to scale sub-exponentially with mode number, in contrast to fully arbitrary unitary implementations where loss scales exponentially with circuit depth. The trade-off is that such circuits implement a restricted, structured class of unitaries, and a substantial body of work has developed both hardness guarantees~\cite{deshpande_quantum_2021} and efficient classical simulation methods for this regime; we discuss the latter in \cref{sec:limited-interferometer}.

The first experimental realisation of this architecture, Borealis~\cite{madsen2022quantum}, implemented three sequential loops, producing a 216-mode entangled Gaussian state. Unlike the earlier Jiuzhang experiments~\cite{Jiuzhang1, Jiuzhang2}, Borealis featured dynamic programmability over all beam splitter gates and phases, with 1,296 programmable parameters per run, and used photon-number-resolving transition-edge sensors to measure events with up to 219 detected photons and a mean photon number of 125. Borealis was also the first quantum device claiming computational advantage to be made publicly accessible via a cloud service~\cite{xanadu2022borealis}. Shortly after publication, classical simulation methods exploiting the device's photon loss rates were shown to outperform Borealis on statistical comparisons with its ground-truth distribution (see \cref{sec:verification})~\cite{oh2024classical}, putting the quantum advantage claim into question (see \cref{fig:System Scaling}).

\subsubsection{Hybrid space-time}
Purely spatial architectures face scalability challenges as component counts grow with the number of modes. Temporal loop architectures address this with far fewer physical components, but implement a restricted class of unitary evolutions whose limited connectivity makes them more susceptible to classical simulation (see \cref{sec:limited-interferometer}). 

A hybrid approach was formalised in~\cite{su_hybrid_2019} that addresses both concerns, and combines the benefits of lower loss and parallel operation of spatial implementations with the modest component count of temporal ones. They proposed a decomposition of large unitary transformations into smaller spatial interferometers re-used across multiple passes through delay loops, achieving fewer optical elements than a fully spatial realisation.

The fourth Jiuzhang experiment~\cite{liu2026gaussian} realised this kind of architecture. Three 16-mode spatial interferometers are interleaved with two fibre delay-loop arrays. Each interferometer spreads photons across all spatial modes; the subsequent delay loops then distribute those spatial modes across time bins, entangling sets of squeezed states injected at different times with each other. We illustrate a smaller version of the architecture in \cref{fig:Experiments}b. Each successive interferometer-loop stage multiplies the number of interconnected modes, so that three stages yield thousands of fully connected spatio-temporal modes from just three 16-mode interferometer chips. Crucially, the connected mode count scales multiplicatively with the physical component count, allowing the architecture to incorporate 1,024 squeezed states into an 8,176-mode circuit with detection events of up to 3,050 photons from only 4 light sources. This is an order-of-magnitude increase over previous demonstrations, and has sufficient connectivity, circuit depth and low loss to resist state-of-the-art classical simulation to date.

Another recent experiment implements
a similar architecture with the delay loops integrated on-chip alongside the
interferometers~\cite{fu2026chip}. However, its smaller spatial interferometers and shorter delay loops limit the
connectivity between modes; it remains to be seen how robust this experiment will be to classical simulation methods exploiting these features (\cref{sec:limited-interferometer}).

\begin{table*}[ht]
\centering
\small

\resizebox{\textwidth}{!}{%
\begin{tabular}{@{}llccll@{}}
\toprule
\textbf{Experiment}
    & \textbf{Source}
    & \textbf{Modes}
    & \textbf{Max.\ photons}
    & \textbf{Circuit structure}
    & \textbf{Detectors} \\
\midrule
\multicolumn{6}{@{}l}{\textit{Spatial}} \\[2pt]
Jiuzhang 1.0~\cite{Jiuzhang1}
    & squeezed
    & 100   & 76    & Fixed unitary
    & Threshold       \\
Jiuzhang 2.0~\cite{Jiuzhang2}
    & squeezed
    & 144   & 113   & Fixed unitary; phases programmable
    & Threshold       \\
Jiuzhang 3.0~\cite{Jiuzhang3}
    & squeezed
    & 144   & 255   & Fixed unitary; phases programmable
    & Pseudo-PNR      \\
X8~\cite{arrazola2021quantum}
    & squeezed (on-chip)
    & 8     & 15    & 2$\times$4-mode universal
    & PNR             \\
Ascella~\cite{maring_versatile_2024}
    & QD (single-photon)
    & 12    & 6     & Universal
    & Threshold       \\
Qolossus 3D~\cite{dimicco_boson_2026}
    & QD (single-photon)
    & 128    & 4     & Programmable 3D waveguide array
    & Threshold       \\
    
\midrule
\multicolumn{6}{@{}l}{\textit{Temporal}} \\[2pt]
Time-bin QD~\cite{HeTBI2017}
    & QD (single-photon)
    & 8     & 4     & Recirculating loop
    & Threshold       \\
Borealis~\cite{madsen2022quantum}
    & squeezed
    & 216   & 219   & Sequential 3-loop
    & PNR             \\
Babbage~\cite{yu2025topological}
    & squeezed
    & 40    & 7   & Recirculating loop
    & Threshold       \\
\midrule
\multicolumn{6}{@{}l}{\textit{Hybrid space-time}} \\[2pt]
Jiuzhang 4.0~\cite{liu2026gaussian}
    & squeezed
    & 8{,}176 & 3{,}050 & 3 spatio-temporal layers
    & Threshold       \\
\bottomrule
\end{tabular}%
}
\caption{Summary of the boson sampling experiments discussed, grouped by the domain of the interferometer. Sources are either squeezed-light sources or quantum-dot (QD) single-photon sources; detectors are threshold, pseudo-photon-number-resolving (pseudo-PNR) or photon-number-resolving (PNR). Max.\ photons is the largest number of photons detected in a single sample. Claims of quantum computational advantage and their subsequent classical challenges are shown in \cref{fig:System Scaling}.}
\label{tab:experiments}
\end{table*}

\subsection{Simulation methods}
\label{sec:simulation_methods}

Though simulating an ideal boson sampling experiment is classically hard, the development of progressively more efficient algorithms has helped identify the boundaries for quantum advantage. We first review exact methods for simulating ideal experiments. Real experiments, however, deviate from the ideal setting in ways that can make them easier to simulate: restricted interferometer architectures limit the connectivity between modes, and imperfections such as loss and distinguishability suppress multi-photon interference. We then discuss algorithms exploiting each of these, before turning to the estimation of specific observables, which can remain classically tractable even when sampling is not.

\subsubsection{Ideal simulation}
\label{sec:ideal-sim}

\paragraph{State vector}
The most straightforward approach for classically simulating boson sampling is to calculate the full output state vector, which for $n$ photons in $m$ modes has $D = \binom{n+m-1}{m-1}$ components (\cref{sec:Linear_Boson_Sampling}). A naïve approach computes each output amplitude independently as the permanent of an $n \times n$ submatrix of $U$, at cost $\mathcal{O}(n 2^n)$ per amplitude~\cite{ryser1963combinatorial}. The strong linear optical simulation (SLOS) algorithm~\cite{heurtel2023strong} substantially improves on this by propagating the state photon-by-photon through the interferometer, exploiting the shared structure between output amplitudes, and computes the complete output distribution in time $\mathcal{O}(nD)$: linear in the number of output states, and a factor of $2^n$ faster than the permanent-based approach. Its memory requirements nonetheless remain prohibitive, with a full state-vector simulation of 16 photons in 40 modes already requiring around a petabyte.

\paragraph{Metropolised independence sampling}
Computing the full output distribution goes far beyond what the boson sampling task actually requires, which is only to draw samples from it. The first classical algorithm to exploit this gap was based on Metropolised Independence Sampling (MIS)~\cite{neville2017classical}. MIS is a Markov chain Monte Carlo method that starts from a proposal distribution: one that can be sampled efficiently classically and serves as a close `first guess' at the target. For SPBS this was taken to be the distribution of distinguishable, i.e.\ non-interfering, photons. Candidate outcomes are drawn from the proposed distribution one at a time, and each is accepted or rejected probabilistically according to how much more likely it is under the true boson sampling distribution than under the proposal, relative to the current candidate state of the chain. If a candidate is rejected, the current state is repeated. This chain is guaranteed to eventually converge such that each next outcome drawn comes from the ideal boson sampling distribution.

This method achieved significantly improved classical sampling efficiency, producing a 30-photon sample in around half an hour on a standard laptop, at a time when the largest experiments had used five photons, and it was the first result to cast serious doubt on the near-term prospects for quantum advantage with boson sampling. The approach was later extended to Gaussian boson sampling~\cite{bulmer2022boundary}. Its central weakness is the length of the chain required to draw independent samples, which means this algorithm does not directly produce an accurate sample `out-the-box'. Exact chain-rule samplers, which draw samples exactly from the boson sampling distribution at roughly the cost of computing one output probability, have since become the standard; we review these next.

\paragraph{Chain rule}
\label{sec:ideal-chain-rule}

As a more efficient alternative, methods have been developed to directly produce samples from the correct probability distribution without fully computing the output state vector. For single-photon boson sampling, a generic method for doing so was first developed in~\cite{Cliffords2018}. This algorithm generates samples photon-by-photon, assigning them output modes sequentially. At each step, one only needs to compute the marginal probability distribution of the new photon's mode assignment, conditioned on all the previous photons, implementing the chain rule of probability. The complexity of this algorithm then scales according to the time to compute a permanent defining these marginal probabilities, rather than with the entire size of the state space (see \cref{tab:simulation}). Clifford and Clifford later derived an improved algorithm~\cite{clifford_Fasterclassicalboson_2024}, which bounds the average-case time complexity. In practice, based on benchmark tests performed on a supercomputer with 312,000 CPU cores, chain-rule sampling can be used to simulate experiments with up to  $\sim 50$ photons~\cite{wu2018benchmark}.

For Gaussian boson sampling, the first exact sampler to avoid computing the whole state space operated mode by mode, propagating the state as each mode was measured, but it still required exponential time and memory~\cite{Quesada2018}. This memory overhead motivated the development of a chain-rule sampler that needs only polynomial memory and applies to all variants of Gaussian boson sampling~\cite{quesada_ExactsimulationGaussian_2020}.  Exact sampling also proceeds via the chain rule of probability, but sequentially samples the photon number in each mode conditioned on previous outcomes, as there is no determinate number of photons. The marginal of a Gaussian state is again a Gaussian state whose covariance matrix can be computed efficiently, so each conditional distribution is accessible at cost proportional to
evaluating a hafnian of the relevant submatrix. The total complexity to produce one sample of $n$ photons from an $m$-mode device is then bounded by the time taken to evaluate a hafnian. Faster algorithms  were subsequently developed for more general displaced or mixed-state cases~\cite{bulmer2022boundary, quadratic_speedup_quesada}. They reduce the leading factor of simulation complexity from $2^n$ to $2^{n/2}$, with further reductions when collisions occur between output photons. On a supercomputer with $\sim $100,000 CPU cores, this method was shown to simulate up to 92 photons in 100 modes~\cite{bulmer2022boundary}. 

\subsubsection{Exploiting hardware restrictions}
\label{sec:limited-interferometer}
Theoretical proposals for boson sampling initially assumed Haar-random unitary transformations, but building large interferometers that can perform these transformations is challenging. Some experiments have thus considered simpler interferometer architectures (\cref{sec:experiments}). A natural question is then how the reduced set of transformations and limited connectivity between modes affects the computational complexity of these schemes, and whether they can be exploited for more efficient classical simulation. Answering these questions helps inform the design of future experiments.

\begin{figure}[t]
  \centering
  \hspace*{-0.8cm}%
  \includegraphics[width=0.9\textwidth]{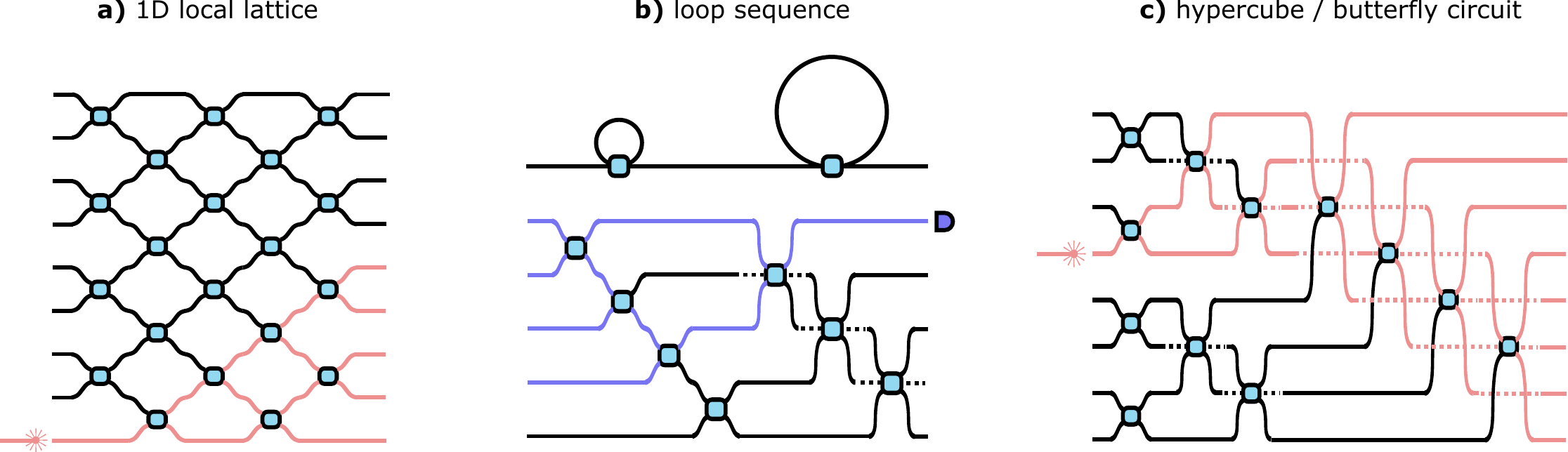}
  \caption{\textbf{Restricted interferometer architectures and their causal cones.}
\textbf{a)} Shallow one-dimensional rectangular scheme. Beam splitters only act on nearest-neighbour modes, and interaction layers interleave to allow the spread of photons. In red, we track that light from an input mode cannot reach all outputs. \textbf{b)} A single-spatial-mode system with two delay loops composed in sequence, (\textbf{bottom}) equivalent spatial representation of this system. The loops have lengths 1 and 2 time-bin units. Here, we colour the \emph{backward} causal cone, showing the paths through the circuit that may affect the measurement of the top mode, corresponding to the first time bin. \textbf{c)} A \emph{butterfly} circuit. The shallow layers of beam splitters are sufficient for input light to reach all modes.}
  \label{fig:causal-cone}
\end{figure}

\paragraph{Restricted schemes with local interference}
\label{sec:local_interference}

A sufficiently shallow interferometer with only local interference has limited connectivity between input and output modes, described by \emph{light cones} which denote which output of the circuit is reachable by photons at a given input. For example, an interferometer consisting of nearest-neighbour beam splitters with low depth contains some input modes that cannot reach all outputs  (\cref{fig:causal-cone}a). The degree of locality of such an interferometer can be described using its \emph{bandwidth} $w$, which denotes the furthest number of modes that light can travel from its input mode to an output mode. A low bandwidth gives the unitary matrix being implemented a banded structure, which allows hafnian and permanent matrix functions to be calculated more efficiently~\cite{cifuentes_efficienttreedecomposition_2016, qi_Efficientsamplingshallow_2022}. Combined with the chain rule sampling techniques described previously, this has led to a GBS sampling algorithm with a runtime of $\cO(m n w 2^w)$: exponential in bandwidth rather than photon number~\cite{qi_Efficientsamplingshallow_2022, yang_Speedingclassicalsimulation_2024}.

A more general method exploits locality through \emph{treewidth} $\omega$, a generalisation of bandwidth based on a graph-theoretic notion of the connectivity of the circuit~\cite{Oh2021}. Treewidth is never larger than bandwidth and can be smaller for certain schemes as it is independent of mode ordering: for instance $\omega = 1$ when photons from different sources never meet in the circuit, regardless of circuit depth~\cite{Oh2021}. A chain rule sampler can exploit faster hafnian and permanent calculation methods for circuits with small treewidth to generate SPBS samples in time $\cO(m n^2 \omega^2 2^\omega)$, and GBS samples in time $\cO(m n \omega^2 2^\omega)$~\cite{Oh2021}. Further work has since improved the bound for SPBS by a factor of $m$ in the collision-free regime~\cite{novak_2024}.

Aimed at computing probability amplitudes (strong simulation) rather than sampling, a Feynman path sum technique has been developed for single-photon boson sampling that exploits the same light-cone structure: output amplitudes are calculated by summing over all the ways photons can travel through the circuit to reach a given outcome, using light cones to discard paths that are impossible~\cite{Balthazar26}. Shallow circuits admit few such paths, giving a cost that grows exponentially with depth. 

In all of the algorithms above, the classical simulation complexity of interferometers with local interference structures is no longer exponential in the number of photons, but rather in the connectivity of the circuit, restricting the scope for achieving an advantage over classical methods with such schemes. To retain complexity exponential in the number of photons $n$, the connectivity of a local circuit must grow in proportion to $n$, which for circuits consisting of local interactions requires a depth that scales with the size of the system~\cite{clements_Optimaldesignuniversal_2016}.

\paragraph{Restricted schemes with non-local interference}

To overcome the limitations of circuits that only implement local interference while maintaining a small number of optical components, several restricted architectures have been proposed that couple modes that are further apart. Time-domain architectures (\cref{sec:time-domain}) provide a straightforward way of implementing non-nearest-neighbour interactions. In these architectures, photons enter at regular intervals, defining \emph{time-bin modes}, and a loop of length $\ell$ delays photons by $\ell$ time bins, connecting each mode $a$ to mode $a + \ell$. This creates a circuit equivalent to a staircase structure (\cref{fig:causal-cone}b). While the long-range connectivity of loops precludes the use of simulation methods based on bandwidth, depth is still an important factor: a tensor-network method was used to show that a circuit with just a single loop can be simulated in polynomial time $\cO(m^2 n^5)$~\cite{Lubasch_2018}.  However, architectures with additional loops are harder to simulate. It has been 
shown that circuits with loops of geometrically growing lengths ($1, \ell, \ell^2, \dots$) implement a high-dimensional lattice that retains the hardness of boson sampling, even for a constant number of loops~\cite{deshpande_quantum_2021}.

Loop-based schemes can only access a fraction of the full Fock space of possible outcomes, which can be counted using lattice-path formalisms~\cite{bradler_certain_2021, Novak2025boundariesquantum}. State-vector simulators for SPBS can exploit this by tracking only the reachable states, and by measuring each mode as soon as all the beam splitters in its backward causal cone have been applied (\cref{fig:causal-cone}b), collapsing the state into a smaller subspace. With this method, the limit of simulability was found to lie at single-photon architectures with loops of lengths 1, 5 and 25, which required around 16 petabytes of memory, at the edge of the supercomputers available in 2024~\cite{Novak2025boundariesquantum}.

Another example of a non-local architecture avoiding the connectivity pitfalls of \cref{sec:local_interference} is the \emph{butterfly circuit} (\cref{fig:causal-cone}c) studied in~\cite{go_ExploringShallowDepthBoson_2024}. In the first layer, each mode is coupled to its immediate neighbour; in the second, to the mode two positions away; in the third, to the mode four positions away; and so on, with the distance doubling in each layer, implementing a high-dimensional hypercube, another kind of lattice. After only $\log_2 m$ layers in an $m$-mode circuit, every input mode is connected to every output mode. Numerical evidence shows that a few repetitions of this circuit with random beam splitters closely resemble a global Haar-random unitary, suggesting that such a shallow scheme may be able to meet the conditions for hardness~\cite{go_ExploringShallowDepthBoson_2024}. Building on this, follow-up work proved that approximating output probabilities is \textsf{\#P}-hard for a \emph{kaleidoscope} architecture, formed by placing two butterfly circuits back to back, even in the presence of some loss~\cite{go_computational_2024}.

\subparagraph{}
The development of improved classical simulation algorithms has set tighter boundaries on which circuit architectures could facilitate quantum advantage, making these methods an important tool for informing experimental design. The largest-scale experiment to date, Jiuzhang 4.0, has now moved to a hybrid spatio-temporal scheme, combining the long-range interactions of loop-based circuits with fully connected spatial interferometers, which has so far proved to be resistant to structure-based simulation methods such as treewidth samplers~\cite{liu2026gaussian}. In the absence of complexity results for such schemes, it remains open whether methods tailored to their specific structure could render them susceptible to more efficient classical simulation. Furthermore, while some methods exploiting restricted interferometers already account for loss~\cite{qi_Efficientsamplingshallow_2022, Novak2025boundariesquantum, oh_classical_2025}, combining structure-based approaches more systematically with experimental imperfections remains an interesting direction (see \cref{sec:approximating-imperfect-experiments}). We also note a gap between results applicable to SPBS and GBS: for example, methods exploiting the loop structure for GBS remain largely unexplored.

\subsubsection{Approximating imperfect experiments}
\label{sec:approximating-imperfect-experiments}

Photonic implementations of boson sampling inevitably suffer from imperfections. It is thus important to study whether any claims of quantum advantage are dampened by these deviations away from the theoretical model. A significant body of work has gone into showing that several types of imperfections do make boson sampling easier to simulate. In this section we review the main sources of experimental error and how they can be exploited for more efficient simulation.

\paragraph{Experimental imperfections}

\subparagraph{Loss}
Unlike matter-based qubits, photons interact weakly with their environment, so they are largely free of the dephasing and depolarising noise that affects other platforms. Instead, the main source of experimental error in photonic platforms is loss: photons can be lost to the environment while moving through a circuit. Moving through any component causes some fraction of the light to be lost, so overall transmission rates fall exponentially with circuit depth. Since the cost of simulating boson sampling generally grows exponentially with the number of detected photons (\cref{tab:simulation}), photons lost along the way make experiments easier to simulate. Loss also mixes the quantum state with vacuum, moving it closer to classical states that are easier to sample from. Hardness arguments survive the loss of a small number of photons~\cite{brod2016loss, go2025lossygbs}, but once the total amount of loss in the system crosses a threshold, there are classical models that can approximate the experiment to bounded error~\cite{oszmaniec2018classical, garcia2019simulating, qi2020regimes, go2026polynomial, lim2026boson, angrisani2026polynomial}.

\subparagraph{Distinguishability} 
For ideal photon interference, the photons must be identical in spectrum, arrival time, and polarisation, which is challenging to achieve in practice. Fully distinguishable photons do not interfere at all, and behave like classical particles. Photons in real experiments lie between these two regimes; this suppresses the magnitude of higher-order interference terms. As such, simulations that only consider a small subset of photons interfering at a time, and the remaining photons as classical particles, have been shown to effectively approximate the output statistics of such setups. Sufficient amounts of distinguishability can thus push systems into being efficiently simulable classically~\cite{Renema2018, shi2022effect, Moylett_2019}.

\subparagraph{Detector errors}
Detectors themselves contribute noise to the system, most notably through \textit{dark counts} in which a detector registers a click in the absence of a photon being present. Although current superconducting-nanowire and transition-edge detectors have low enough dark-count rates such that this is rarely the primary source of experimental error, it is still important to demonstrate these errors do not undermine the complexity of sampling. Sufficiently high dark-count rates, alongside loss, can push boson sampling into an efficiently classically simulable regime~\cite{rahimi-keshari2016, qi2020regimes}.

\subparagraph{}
These imperfections affect boson sampling in a common way: suppressing multi-photon interference effects and moving the output closer to what a classical model could produce. Any estimate of the complexity of a boson sampling experiment must therefore account for all such sources of error together, and several works treat them jointly: loss, distinguishability, and detector noise can be combined into a single effective parameter governing simulability~\cite{Moylett_2019, qi2020regimes}. Other imperfections that arise in experiments can also often be reduced to those above. Imperfect squeezed-light sources can at times be modelled as additional loss~\cite{qi2020regimes}, and noise in the interferometer is equivalent both to loss compensated by dark counts and to partial distinguishability~\cite{shchesnovich2019noise}.

\paragraph{Approximate simulators}
Asymptotic results based on complexity-theoretic arguments are foundationally important to provide guidance on which regimes may achieve advantage. However, after the first quantum advantage claims of the Jiuzhang series and Borealis~\cite{Jiuzhang1, madsen2022quantum}, explicit practical classical algorithms became important in the debate of the boundary of advantage. These are used to check whether classical samples can match or outperform the experimental data on the statistical tests used to validate it against the ground-truth distribution (\cref{sec:verification}).

As imperfections suppress multi-photon interference effects, experimental realisations of boson sampling often struggle to reproduce high-order correlations present in the ideal distribution. A class of approximate samplers exploits this by reproducing statistics of a boson sampler only to lower order correlations. A Boltzmann machine calibrated against the 1st and 2nd order correlations in GBS was proposed to try to replicate data for the Jiuzhang 1.0 and 2.0 experiments, and it was shown this coarse-grained approximation outperformed the experiment on several statistical tests~\cite{villalonga2022}. The same work also proposed a greedy sampler that iteratively builds a set of bit strings that match the correlations of a boson sampling distribution to a fixed order~\cite{villalonga2022}. Again, even at second order this sampler could outperform the aforementioned experiments. While the Jiuzhang experiments did reproduce some higher-order statistics, their effect on some of the statistical tests used was negated by the inaccuracy of lower order correlations.

A more recent approach exploiting the same effect expresses the conditional output probabilities through an expansion in cumulants truncated at order $k$, and approximates the marginal probabilities appearing in each term~\cite{dodd2025}. The algorithm was demonstrated to generate 10 million samples in two hours replicating up to 5th order effects, which was shown to be sufficient to outperform samples gathered from the Jiuzhang 2.0 and 3.0 experiments. 

Another approach to approximate simulation is to consider an approximate model of the output state. The first classical algorithm to challenge the Jiuzhang 3.0 and Borealis experiments was a tensor-network method, which represents the output state as a matrix product state (MPS): a chain of small tensors, one per mode, whose size grows with the entanglement between modes~\cite{oh2024classical}. It exploits the fact that photon loss substantially reduces the effective complexity of the output state. Specifically, the lossy Gaussian state produced by the device is decomposed into a mixture of displaced pure Gaussian states (pure Gaussian states shifted away from the origin in phase space), each with a significantly lower average photon number than the inputs. This method then only needs to simulate the entanglement among a much smaller number of photons, avoiding the prohibitive cost of full tensor-network simulations of photonic states~\cite{vidal2003efficient}. The method nonetheless demands substantial computational resources: the implementation in~\cite{oh2024classical} uses one GPU per mode.
A subsequent method substantially accelerated MPS preparation by constructing the local tensors without evaluating a hafnian for each entry~\cite{liu2026lowentanglement}, and the framework has also been extended to single-photon inputs~\cite{park2025matrix}.

As introduced in \cref{sec:GBS}, instead of describing states in terms of photon numbers, they can be written as distributions over position and momentum, known as phase-space representations. As discussed further in sections \ref{sec:approximating-observables} and \ref{sec:verification}, this representation can make otherwise difficult observable-estimation tasks tractable. However, for non-classical states of light, their phase-space representation does not directly give a valid probability distribution for photon-number sampling. A recent preprint has proposed a method to overcome this, projecting each phase-space sample onto the nearest classical state of light, correcting the resulting distortions in low-order correlations, and then drawing photon counts~\cite{goodman2026gaussian}. This method is reported to outperform the Jiuzhang 2.0, Jiuzhang 3.0 and Borealis experiments on some metrics while requiring only modest computational resources, with samples for Jiuzhang 3.0 generated using 50 CPU cores. Evaluation of this method has so far focused mainly on low-order moments, marginals and grouped count distributions; it has yet to face the larger-scale cross-entropy tests reported for Jiuzhang 4.0~\cite{liu2026gaussian} (see \cref{sec:verification} for a review of these validation methods).

\subparagraph{}
 These results are important for assessing near-term quantum advantage, since current claims are necessarily made for imperfect devices. More broadly, this work has sharpened the distinction between the hardness of ideal Gaussian boson sampling and the classical simulability of noisy experimental implementations, establishing approximate simulation methods as a key tool for evaluating present-day photonic experiments~\cite{oh2024classical}. The recent Jiuzhang 4.0 experiment~\cite{liu2026gaussian}, sending 1,024 squeezed states into a programmable circuit with 8,176 modes, remains to this date unchallenged by any classical simulation. It is likely that further theoretical and implementation improvements to existing techniques~\cite{oh2024classical,dodd2025} or the invention of novel ones will be needed to challenge Jiuzhang 4.0. Overcoming experimental imperfections, chiefly loss, nonetheless remains a central challenge for boson sampling experiments;
 we discuss in \cref{sec:future-paradigms} how going beyond linear boson sampling with nonlinear operations can make experimental claims of advantage more robust to loss~\cite{bressanini2022}.
        
\subsubsection{Approximating observables}
\label{sec:approximating-observables}

While the task of boson sampling itself is to draw samples from a specific output distribution, several applications instead consider estimating a set of observables from the generated samples. Boson sampling generally measures in the photon-number basis, so accessible observables are functions $f(\underline{n})$ of the output measurements $\underline{n} = (n_1, \ldots, n_m)$, averaged over samples. These are expectation values of operators diagonal in the Fock basis. Hardness results for sampling do not automatically translate to the hardness of estimating these quantities, so it is important to give specific attention to which observable-estimation tasks may allow for quantum advantage.

\paragraph{Low-order correlations}

It can readily be verified that average per-mode photon numbers $\langle n_i \rangle$ are easy to calculate classically: this is equivalent to calculating the intensity distribution of classical light sent through an interferometer. Extending to higher orders, $k$th-order correlations between output modes are given by the cumulants of the photon-number distribution, which are polynomials in the moments $\langle n_{i_1}\cdots n_{i_s}\rangle$ up to order $k$~\cite{cardin2024photon}. These depend only on interference between up to $k$ photons, and can be calculated classically in time polynomial in the system size for fixed $k$, for both single-photon~\cite{mayer_counting_2011, thomas2025shedding} and Gaussian states~\cite{cardin2024photon}. This is exactly the property exploited by the approximate samplers in the previous section to generate samples whose correlations are accurate up to a given order~\cite{villalonga2022, dodd2025}.  It is also therefore possible to classically calculate the average value of photon-number polynomials, with a runtime growing exponentially only in the order $k$ of the highest-order term present~\cite{makarovskiy2026trainability, monbroussou2026classical}.

\paragraph{Phase-space methods}
Phase-space approaches have proved a promising path to more general methods for estimating observables. These algorithms rely on writing states or observables as distributions over phase space, in which linear optics performs simple operations, allowing observable estimation to often become more tractable.  One of the first approaches for single photons showed that expressing the input state in terms of entirely classical coherent states of light allowed for efficient estimation of low-order correlations and grouped probabilities~\cite{Opanchuk2018simulating}, an approach later extended to GBS  comparing directly against experimental data~\cite{drummond2022simulating}. Observables estimating the overlap of two states are the core behind quantum kernel machines (see \cref{sec:machine-learning}), but reducing their calculation to Monte Carlo integration against the phase-space representations of the states has shown that these observables admit efficient classical estimation whenever the states involved have limited phase-space negativity, for example Gaussian states~\cite{chabaud2024phase}. A phase-space Monte Carlo sampling approach has also led to a general algorithm that allows for efficient additive-error estimates of product observables on product input states, as long as the observable has a polynomially bounded norm~\cite{Lim_Oh_2025_LON}. The efficiency of this algorithm is limited only by observables that cannot be decomposed into a polynomial number of product terms, or whose terms have large norm. Overall, phase-space approaches show that observables need not be estimated through the hard task of sampling photon-number outcomes: they can instead be built up from phase-space samples, which can be drawn efficiently. The cost of estimation is then set by the variance of the resulting estimator, just as estimates from a boson sampler are limited by the variance of its samples.

\paragraph{Output probabilities}
Estimating output probabilities of a boson sampler can in itself be posed as an observable estimation task, by considering an operator projecting onto a photon-number outcome. As these probabilities are given by squared permanents or hafnians, this is closely tied to estimating the matrix functions themselves. Such probabilities were long known to be efficiently estimable to additive error for single-photon inputs~\cite{gurvits2005complexity}, and the method of~\cite{Lim_Oh_2025_LON} extends this to arbitrary product input states, including squeezed states. However, as these probabilities are generally exponentially small, an additive estimate is typically no better than setting the probability to zero. The exception is when the output distribution is polynomially sparse, in which case boson sampling does indeed become efficiently classically simulable~\cite{Lim_Oh_2025_LON}. We contrast this with gate-based regimes, where additive estimation of output probabilities is \textsf{BQP}-complete, \textsf{BQP} being the general complexity class for problems a universal quantum computer can efficiently solve. Notably, as we discuss in \cref{sec: Adaptive}, with the addition of adaptive measurements, estimating output probabilities of a boson sampler even to additive error becomes \textsf{BQP}-complete~\cite{knill2001scheme, chabaud_quantum_2021}.

\subparagraph{}
Taken together these works outline a central lesson for developing applications for boson sampling: many observables remain efficiently classically simulable despite exact sample-level simulation remaining hard. Estimating observables with a boson sampler is itself limited to the additive precision of finite sampling, similar to the bottleneck of some of the classical algorithms developed above. As a result, the observables demonstrated to be efficient to estimate on a quantum device such as those with a low order, or support on few modes, also often allow for efficient classical simulation. These results have cast doubt on the possibility of exponential advantage for observable-estimation tasks, but potential remains in the pursuit of regimes that may show significant polynomial advantage over classical methods, as suggested by recent work~\cite{monbroussou2026classical, makarovskiy2026trainability}.

\begin{table*}[ht]
\centering
\small
\begin{tabular}{@{}llcll@{}}
\toprule
\textbf{Method}
    & \textbf{Model}
    & \textbf{Classical cost}
    & \textbf{Task}
    & \textbf{Applicability} \\
\midrule
\multicolumn{5}{@{}l}{\textit{Exact; arbitrary interferometer}} \\[2pt]
SLOS~\cite{heurtel2023strong}
    & SPBS
    & $\cO(n\binom{n+m-1}{m-1})$
    & Full distribution
    & Universal       \\
Chain rule~\cite{Cliffords2018}
    & SPBS
    & $\cO(n2^n) + \cO(mn^2)$
    & Sampling
    & Universal       \\
Chain rule~\cite{bulmer2022boundary}
    & GBS
    & $\cO(mn^3 2^{n/2})$
    & Sampling
    & Universal       \\
\midrule
\multicolumn{5}{@{}l}{\textit{Exact; restricted interferometer}} \\[2pt]
Banded chain rule~\cite{yang_Speedingclassicalsimulation_2024}
    & GBS
    & $\cO(mnw2^w)$
    & Sampling
    & Small bandwidth $w$ \\
\multirow{2}{*}{Tree decomp.\ chain rule~\cite{Oh2021}}
    & SPBS
    & $\cO(mn^2\omega^2 2^\omega)$
    & \multirow{2}{*}{Sampling}
    & \multirow{2}{*}{Small treewidth $\omega$} \\
    & GBS
    & $\cO(mn\omega^2 2^\omega)$
    & & \\
Collapsing state vector~\cite{Novak2025boundariesquantum}
    & SPBS
    & $\cO\big(m\Lambda\,\ell^{2(\Lambda-1)}\,2.6^{\ell^{\Lambda-1}}\big)$
    & Sampling
    & $\Lambda$ loops of lengths $1, \ell, \dots, \ell^{\Lambda-1}$ \\
\midrule
\multicolumn{5}{@{}l}{\textit{Approximate}} \\[2pt]
Greedy sampler~\cite{villalonga2022}
    & GBS
    & $\cO(mk2^k)$
    & Approx.\ sampling
    & \makecell[l]{Approximately correct\\marginals up to order $k$} \\
MPS tensor network~\cite{oh2024classical}
    & GBS
    & $\cO(c\,m d\chi^2)$
    & Approx.\ sampling
    & High photon loss \\
Cumulant emulator~\cite{dodd2025}
    & GBS
    & $\cO(m^k)$
    & Approx.\ sampling
    & \makecell[l]{Approximately correct\\marginals up to order $k$} \\
\midrule
\multicolumn{5}{@{}l}{\textit{Observable estimation}} \\[2pt]
Phase-space Monte Carlo~\cite{Lim_Oh_2025_LON}
    & SPBS/GBS
    & $\cO(m^2\|O\|_2^2/\varepsilon^2)$
    & Additive-error estimate
    & \makecell[l]{Product observables} \\
\bottomrule
\end{tabular}%
\caption{Classical methods for simulating boson sampling with $n$ photons in $m$ modes. Costs are per sample unless stated otherwise: SLOS returns the full output distribution, phase-space Monte Carlo returns an estimate of the expectation value of an observable $O$ to additive error $\varepsilon$, and for the MPS method the cost is that of constructing the matrix product state. Here $w$ is the interferometer bandwidth, $\omega$ its treewidth, $\Lambda$ the number of loops (of lengths $1, \ell, \ldots, \ell^{\Lambda-1}$), $k$ the order of the reproduced marginals, $\chi$ and $d$ the bond dimension and local Fock-space cutoff of the MPS, and $c$ the cost of evaluating one hafnian per tensor entry, which grows exponentially with the photon number of the corresponding Fock configuration.}
\label{tab:simulation}
\end{table*}

\subsection{Verification of boson sampling}
\label{sec:verification}

Verification is a crucial aspect of any boson sampling experiment aiming to demonstrate quantum computational advantage: any claim must demonstrate that the task done by the experiment was indeed sufficiently close to the ideal one. The verification of a quantum computation can be thought of as an interactive game between a prover holding a quantum computer and a verifier with limited computational power, wishing to check the validity of the output of the computation run by the prover~\cite{eisert2020quantum}.


A notable feature of boson sampling is that what makes it hard for classical computers to simulate also makes it hard to verify its results~\cite{gogolin2013boson}. Hardness guarantees apply only to devices whose output distribution is close to the ideal in total variation distance (TVD): half the sum of the absolute difference between the experimental and ideal probability over all outputs. This calculation is prohibitive on both sides. Exact calculation of the ideal output probabilities is computationally prohibitive, since each is governed by a matrix permanent or hafnian, while a  number of samples exponential in system size is needed from the experiment to estimate the experimental probabilities over all possible outcomes accurately. Moreover, current proofs of hardness for boson sampling require the anticoncentration property of the distribution~\cite{aaronson2011computational}, meaning that the probability is spread across exponentially many outputs, each of which is exponentially unlikely; this by itself precludes a sample-efficient classical verification~\cite{hangleiter2019sample}. As such, in practice, experiments only verify the TVD directly for small instances: Borealis, for example, computed it only for events of up to six photons in a 16-mode configuration~\cite{madsen2022quantum}.

This no-go for efficient verification can be avoided by allowing the use of interactive protocols~\cite{francca2022game}, which involve multiple rounds of interaction between the verifier and the prover. However, efficient interactive protocols for verifying computations have only been developed for qubit-based quantum computers. They require the prover to evaluate cryptographic functions on the quantum state which a boson sampler, restricted to a linear-optical evolution, cannot implement~\cite{mahadev2018classical,bartusek2022succinct}. These protocols also induce a large overhead on the prover's side of additional qubits and gates. It is an outstanding open problem whether such protocols can be adapted to perform practical classical verification of boson sampling.

Instead, as we detail below, several strategies have been developed to partially address the challenge of efficient verification of boson sampling. These strategies all vary in scope, assumptions and guarantees but can be broadly divided into three categories: (i) \textit{characterisation methods}, which provide benchmarks on the boson sampling device and its output quantum state; (ii) \textit{validation methods}, which focus on the classical output of the boson sampler and aim to rule out plausible classical explanations for the observed quantum data, by checking specific features without reconstructing the full distribution; (iii) \textit{certification methods}, which seek stronger guarantees about the quantum device, typically by allowing the verifier to perform trusted quantum measurements on the device's output states.

\subsubsection{Characterisation}
Boson sampling characterisation methods aim to build an accurate model of an experiment. This can be done from the bottom up, by characterising its building blocks (the photon sources, interferometer and detectors), or from the top down, by characterising the output quantum state directly. This model is then used to define the ground-truth distribution against which validation is performed and classical simulators are compared, rather than using the ideal boson sampling distribution, which will generally be far from the experimental output.

Advantage experiments have so far relied on the bottom-up approach. The Jiuzhang series, for example, experimentally profiles the generated input states, characterises the transformation implemented by the interferometer, and profiles the detector efficiency. This model then builds a ground truth to compare against, though per-component characterisation can miss effects that only appear when components are combined. A large family of methods has been developed for characterising linear-optical interferometers specifically. 
Common goals shared by these methods include reconstructing the transfer matrix describing the underlying interferometer~\cite{rahimi2020situ,hoch2023characterization,fanizza2025efficient}, or gauging deviations from linear-optical evolutions~\cite{parellada2024lie,rodari2025observation,arienzo2025bosonic}. Since an interferometer applies the same $m \times m$ linear transform to classical light as well as single photons, this transformation can be reconstructed efficiently using only laser light~\cite{rahimi2013direct, hoch2023characterization}. Intensity measurements of classical light cannot, however, reveal the quality of multi-photon interference that will occur.

A general framework for directly characterising the output states of boson sampling experiments is that of quantum state learning. In this framework, the tested state is assumed to belong to a certain target class of quantum states $\mathcal{S}$, and the goal is to find the classical description of a state in $\mathcal S$ which is $\varepsilon$-close to the tested state in trace distance, by measuring multiple copies of the state. In Gaussian boson sampling the ideal output is a multi-mode Gaussian state. Characterising such a state can be done by estimating its compact description in terms of a mean vector and covariance matrix, which can be done with protocols that are sample- and time-efficient~\cite{mele2025learning,bittel2025energy}. For single-photon boson sampling, sample-efficient learning protocols are available under the assumption that the output state has remained pure~\cite{zhao2025complexity,iosue2025higher}. Without assuming a class of states, properties of the output, such as expectation values of low-degree observables, can be estimated from compact classical descriptions of the state known as classical shadows, built from photon-number measurements after randomly chosen linear-optical transformations~\cite{thomas2025shedding}.

Characterisation methods for boson sampling require assumptions on the tested experiment, such as the class of states the output belongs to, or a model of how the individual components combine. Under these assumptions, they provide an accurate ground-truth model to compare the experiment to. Characterisation alone does not confirm the observed samples are not explained better by an alternative classical model; this is the role of the validation methods discussed next.

\subsubsection{Validation}
The purpose of boson sampling validation methods is to gain confidence that the quantum experiment is indeed solving a task which is intractable for classical computers, by distinguishing the observed distribution from mock-up classical alternatives~\cite{francca2022game}. This is achieved by testing a variety of features that should arise in a genuine boson sampling experiment, in comparison to the ground-truth model of the experiment that has been proposed. We first discuss the tests that have been central to claims of advantage, then briefly survey other approaches.

Bayesian and cross-entropy tests have been central to the claims of advantage made by experiments~\cite{madsen2022quantum,Jiuzhang1,Jiuzhang2,Jiuzhang3,liu2026gaussian}. Bayesian tests compare how likely the observed samples are under the ground-truth distribution versus a proposed classical mock-up~\cite{bentivegna2015bayesian}. These tests can only compare the hypotheses considered, however: Jiuzhang 1.0 passed the Bayesian tests against the alternatives it considered, but was eventually found to be better explained by a previously unconsidered classical model using squashed states, the closest classical analogue of squeezed states~\cite{martinez2023classical}. Cross-entropy tests have acted as a practical stand-in for a comparison to the ground-truth distribution, in place of the total variation distance: they average over the observed samples, weighting each by its probability under the ground truth~\cite{martinez2024linear}. However, this test does not guarantee correctness of the distribution since it can be spoofed by a classical method that builds cheap approximations of states expected to be likely~\cite{oh2023spoofing}. Both tests require only modest numbers of samples since they do not need to profile the entire output distribution. Computing each ground-truth probability is, however, still exponentially costly, so these tests are restricted to small subsystems and then extrapolated.

Other tests estimate observables from the experiment that can also be computed classically in polynomial time, so they can be compared at the full size of the experiment. $k$th-order photon-number correlations depend on the interference effects between up to $k$ photons that underpin boson sampling, and can be calculated classically at a cost exponential only in $k$ (\cref{sec:approximating-observables}). These values are degraded by experimental errors, so probing them directly has been an important demonstration of experiments sampling true quantum interference effects~\cite{madsen2022quantum,Jiuzhang1,Jiuzhang2,Jiuzhang3,liu2026gaussian}. Coarse-grained tests instead group output modes together to see how photons are distributed amongst them; experimental data can be compared to efficient classical estimates of such binned distributions~\cite{wang2016certification,Validation_From_Binning, correa2025experimental,bressanini2025binned}. However, as discussed in \cref{sec:approximating-imperfect-experiments}, since these quantities can be estimated efficiently classically, classical spoofers can also generate samples that reproduce them, with correlator-spoofing samplers used to challenge earlier advantage experiments (\cref{fig:System Scaling}).

Beyond these, a range of other tests have been proposed, including methods that exploit effects predicted by the physics of bosons in linear interferometers, such as bunching~\cite{shchesnovich2016universality} and suppression laws~\cite{tichy2010zero,tichy2014stringent,crespi2016suppression,dittel2018totally,viggianiello2018experimental}, or that check for photon indistinguishability~\cite{viggianiello2018optimal,brod2019witnessing,rodari2025semi} and genuine multi-photon interference~\cite{walschaers2016statistical,liu2016certification,dittel2017many,giordani2018experimental}, while other tests are based on a direct data-driven approach using machine learning to separate experimental and spoofed data~\cite{agresti2019pattern,giordani2023certification}.

The main advantage of these validation methods for boson sampling is that they directly perform efficient statistical tests on the output samples, thus requiring minimal assumptions beyond the model they are compared against. On the other hand, the statistical features that are tested by these methods do not yield strong verification guarantees, and can often be directly spoofed by classical algorithms. While these tests build confidence in the experiment, current hardness arguments apply only to samplers close to the ideal distribution in total variation distance, which no known method can efficiently estimate.

\subsubsection{Certification}
Certification methods provide a middle ground between validation methods and the elusive efficient classical verification for boson sampling. These methods aim to provide stronger guarantees than classical validation by allowing the verifier to make quantum measurements on the output, rather than only receiving classical samples, which avoids no-go results for sample-efficient classical verification~\cite{hangleiter2019sample}. Unlike state learning discussed as a method for characterisation, certification methods test whether the output is close to the ideal directly, with minimal assumptions on prior structure.

Existing certification methods for boson sampling are formulated in a semi-device-independent scenario, in which the prover holds the boson sampler and is challenged to prepare $N$ copies of the ideal output state, while the verifier measures most of these copies using trusted quantum measurements to certify that the remaining states are a small distance from the ideal state. When that is the case, the operational property of the trace distance implies that measuring the remaining copies with photon-number measurements generates samples from a distribution which is close in total variation distance to the ideal boson sampling distribution.

For Gaussian boson sampling,~\cite{abrahao2018boson} proposes to switch between homodyne detection for the verification, using efficient fidelity witnessing for multi-mode Gaussian states~\cite{aolita2014reliable} as a subroutine, and photon-number measurements for the sampling task. For single-photon boson sampling,~\cite{chabaud2021efficient} proposes to switch between heterodyne detection for the verification, and either photon-number measurements or unbalanced heterodyne detection for the sampling task. The assumption that the states provided for certification are identical and independent can be lifted at the cost of a polynomial overhead in the number of copies, both for single-photon boson sampling~\cite{chabaud2021efficient} and Gaussian boson sampling~\cite{wu2021efficient}.

Certification offers a guarantee on total variation distance that characterisation and validation methods cannot, at the cost of requiring trusted quantum measurements. However, the number of copies required and the need for high-efficiency trusted homodyne or heterodyne detection on every output mode makes them challenging to implement for current experiments. Nevertheless, beyond the NISQ era, certification methods have the potential to be an important tool for verification of photonic devices.

\subsection{Applications}
\label{sec:applications}

\begin{figure}[h]
    \centering
    \includegraphics[width=0.95\textwidth]{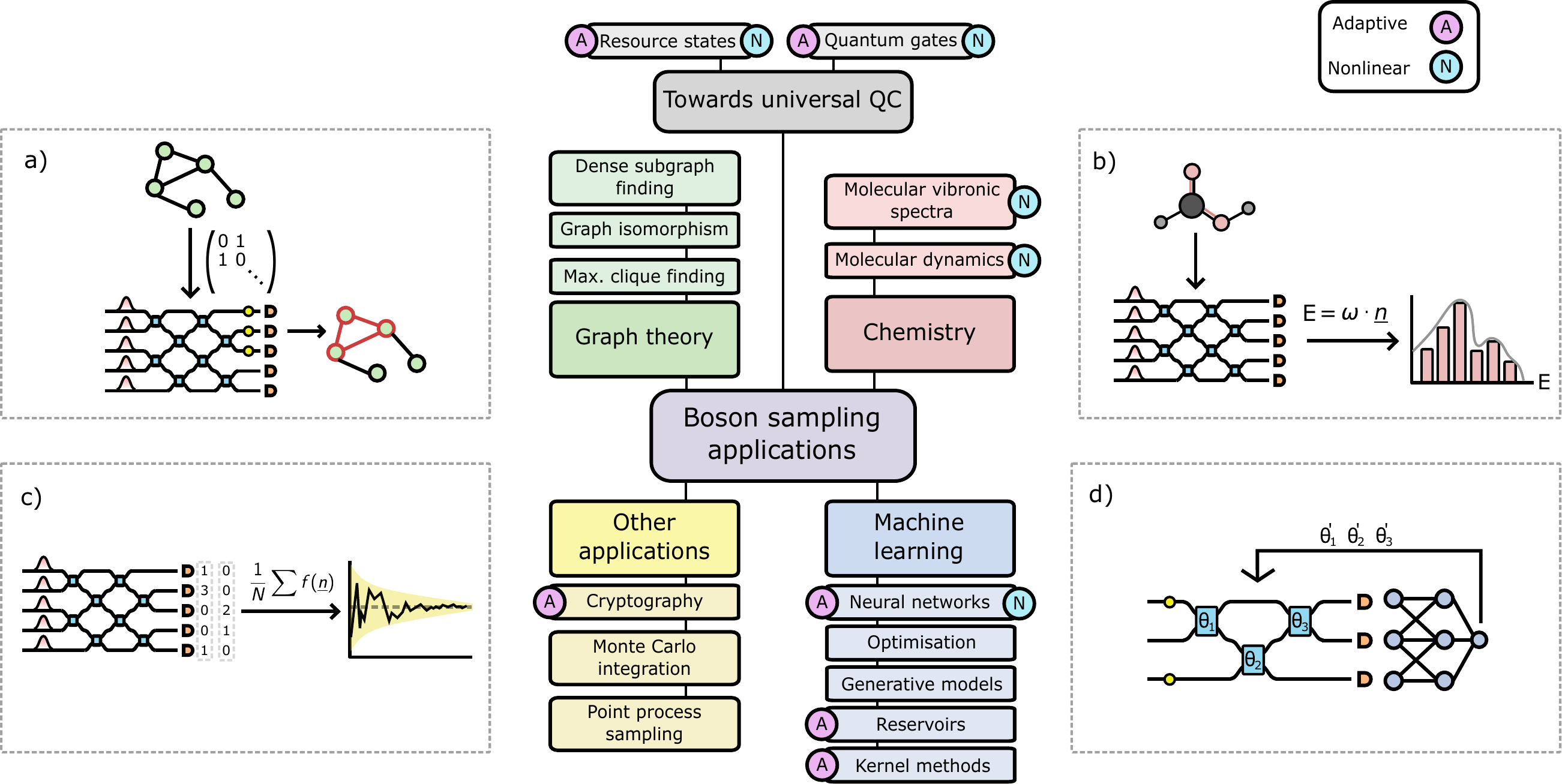}
    \caption{\textbf{Applications of linear boson sampling.} We illustrate the application areas of linear boson sampling discussed in this section, highlighting those whose scope and feasibility may be expanded through adaptive (\cref{sec: Adaptive}) and nonlinear (\cref{sec: nonlinear}) operations. In machine learning and cryptography, these operations enable new protocols, while in chemistry nonlinear operations are necessary to reach regimes beyond efficient classical simulation (\cref{sec: chemistry applications}). More generally, these extensions give access to a broader class of transformations, which allow for universal quantum computation. \textbf{a)} Encoding the adjacency matrix of a graph into the interferometer of a Gaussian boson sampler results in photons being more likely to be detected in modes corresponding to dense subgraphs. \textbf{b)} For a Gaussian boson sampler parameterised by a molecule's vibrational structure, each output sample corresponds to a vibrational transition, and grouping samples by their transition energy constructs the molecule's vibronic spectrum. \textbf{c)} Averaging a function over samples from a Gaussian boson sampler can be used to estimate Gaussian-weighted integrals by Monte Carlo integration. \textbf{d)} Variational quantum algorithms iteratively update circuit parameters to minimise an objective function, calculated from the samples after classical post-processing, often involving a further transformation by a neural network.}
    \label{fig:applications}
\end{figure}

Despite the original motivation of boson sampling as purely a demonstrator for quantum advantage, a wealth of research has been developed in how these systems can be utilised towards useful tasks. Several initial proposals have, however, had their potential dampened by classical approaches showing that the hardness of sampling is not necessarily inherited by tasks built on those samples. In this section, we review the application areas developed for linear boson sampling (\cref{fig:applications}), and highlight both areas where the scope for quantum advantage has been limited, and those with nascent potential for achieving utility, which we draw together in \cref{sec:lessons}.

\subsubsection{Chemistry}
\label{sec: chemistry applications}

The first practical application proposed for boson sampling was motivated by noting that Franck--Condon profiles, the transition intensities between vibrational levels of different electronic states of molecules, can be mapped to Gaussian transformations of light~\cite{huh2015boson}. As such, grouping samples of an appropriately parameterised Gaussian boson sampler produces the molecular vibronic spectra (MVS) of molecules, including so-called Duschinsky-rotation effects which are generally challenging to compute classically~\cite{huh2015boson}. This framework was later extended to be applicable to molecules at a non-zero temperature~\cite{huh2017vibronic}. It was hoped that using the samples from a GBS device would build an estimate of the MVS more efficiently than classical methods. The theoretical framework motivated several proof-of-principle experiments, primarily on photonic processors~\cite{clements2018approximating, zhu2024large} but also on a superconducting bosonic device~\cite{wang2020efficient}, used to construct MVS for small molecules such as tropolone and formic acid. Beyond spectra, the vibrational dynamics of a molecule within a single electronic state can also be mapped onto a linear-optical circuit, with the populations of localised vibrational modes corresponding to photon-number observables at the output~\cite{sparrow2018simulating}.

MVS has now become a paradigmatic example of the fact that the complexity of boson sampling need not carry over to the complexity of its applications. It was first shown that harmonic MVS instances corresponding to the standard squeezed-state Gaussian boson sampling model can be exactly solved by an efficient quantum-inspired classical algorithm~\cite{Oh_2024_MVS}. Subsequent work showed that a more general problem left open by the former approach, in which the molecule starts in an excited vibrational state and the input becomes a displaced squeezed Fock state, can be re-posed as the task of calculating expectation values of phase shifters, allowing it to be tackled by the observable-estimation algorithms discussed above~\cite{Lim_Oh_2025_LON}, which likewise cover the vibrational-dynamics observables of~\cite{sparrow2018simulating}. More recent work has further shown that for certain molecules, such as formic acid and p-benzyne, coherent states or displaced squeezed states already reproduce MVS accurately, despite lacking the multi-mode quantum interference that makes boson sampling hard to simulate~\cite{eickmann2025full}. The meaningful question for MVS applications is not whether a spectrum can be reproduced, but whether a given molecule requires the non-classical resources of the quantum process.

Initial optimism about Gaussian boson samplers as general-purpose solvers for MVS calculations has been tempered by a series of quantum-inspired classical algorithms. Vibronic spectroscopy nonetheless remains a meaningful area for boson sampling applications, as it offers one of the most direct links between the statistics of a boson sampler and the calculation of a physically relevant quantity. While many regimes have been largely discounted as candidates for robust quantum advantage, richer regimes, such as anharmonic potentials requiring non-Gaussian operations, have not yet been reduced to efficient classical algorithms~\cite{Oh_2024_MVS}. The search for quantum advantage in MVS has been fruitful in its own right, driving the development of novel quantum-inspired classical algorithms.

\subsubsection{Machine learning and optimisation}
\label{sec:machine-learning}

Several factors have motivated the development of machine learning applications of boson samplers. First, due to the black-box nature of multiple extant machine learning models, the non-universal nature of boson samplers is less likely to be a limitation. Second, photonic platforms can operate at higher speeds than some other modalities, which is important for practical applications. Third, in other modalities decoherence and the use of deep circuits restrict the trainability and performance of quantum circuits beyond a few tens of qubits~\cite{mcclean2018barren,wang2021noise}. Theoretical results demonstrating trainability in experimentally relevant regimes~\cite{monbroussou2026classical,makarovskiy2026trainability}, and empirical evidence for scaling of machine learning experiments up to hundreds or thousands of modes~\cite{cimini2025large,gong2025enhanced}, present a unique opportunity for photonics. In the following, we review several machine learning applications of boson sampling systems that have been proposed and investigated to date. 

\paragraph{Classification and regression}

\subparagraph{Quantum reservoirs}
In a photonic quantum reservoir computer, an input set of features is encoded into the programmable parameters of a quantum processor, which are typically interferometer phases, beam splitter parameters or input squeezing parameters. The resulting quantum state is measured, resulting in nonlinear output features that are then passed to a trainable classical linear layer to yield a classification or regression result. If the output features are difficult to calculate classically, then the quantum reservoir may provide an advantage. Compared to other quantum machine learning schemes for classification in which the quantum processor must be trained, in reservoir computing only the classical classifier is trained, which requires far fewer runs of the quantum processor~\cite{mujal2021opportunities}.

Some of the largest-scale experimental demonstrations of quantum machine learning to date have been performed with photonic implementations of quantum reservoir computing~\cite{suprano_experimental_2024,zia_reservoir_2025,cimini2025large,gong2025enhanced,rambach2025photonic,joly2025harnessing}. These experimental demonstrations follow several early theoretical proposals~\cite{sakurai2025quantum,nerenberg2025photon,garcia2023scalable}. Of particular note, the experimental implementations in~\cite{cimini2025large} and~\cite{gong2025enhanced} use Gaussian boson samplers with 400 and 8176 modes, respectively, with~\cite{cimini2025large} finding that the use of squeezed states leads to improved classification performance over coherent states, which behave classically.

\subparagraph{Quantum neural networks} Another approach uses boson sampling systems as quantum neural networks (QNNs) for supervised learning tasks such as classification and regression. In these models, the photonic system implements a parametric input--output transformation where the programmable parameters encode the input data and the trainable degrees of freedom. The trainable degrees of freedom are optimised to minimise a task- and data-specific loss function. Measurements in the Fock basis provide nonlinear output features, while the learnable quantum parameters provide trainability beyond fixed reservoirs.

It was found in~\cite{gan2022fock} that the expectation values of measured observables in a photonic quantum neural network can be described by a Fourier series in the circuit parameters, whose highest frequency grows with the number of photons and sets the range of functions the model can represent. While in qubit-based circuits a Pauli rotation can only introduce a single Fourier frequency of the input~\cite{schuld2021effect}, a beam splitter in a photonic system introduces as many Fourier components as there are photons that encounter it. While this suggests a potential expressivity advantage for photonic quantum neural networks, how this effect compares to data encoding schemes designed to increase Fourier expressivity in qubit-based systems such as~\cite{shin2023exponential} is unexplored. Several different implementations of photonic quantum neural networks have been proposed, with physical demonstrations performed in~\cite{ranjan2024proximl,slysz_solving_2026}.

\subparagraph{Quantum support vector machines} A quantum support vector machine uses a quantum circuit to embed classical data into a high-dimensional quantum state space~\cite{havlivcek2019supervised}. The similarity between two data points is measured by how much their corresponding quantum states overlap, which defines a quantum kernel. By comparing a test point to selected training examples through these kernel values, the model constructs a decision boundary that classifies the test point. Quantum support vector machines learn similar functions as quantum neural networks~\cite{schuld2021supervised}, with an important difference being that support vector machines do not require the parameters of the quantum circuit to be trained. Experimental demonstrations of quantum support vector machines on small-scale datasets were performed in~\cite{anai2024continuous,yin2025experimental}.

Though this body of work shows the feasibility and scalability of boson sampling to operate as quantum reservoirs, support vector machines and neural networks, further work is required to demonstrate a practical advantage over classical methods. First, as noted in~\cite{cimini2025large,monbroussou2026classical,makarovskiy2026trainability}, the choice of observable plays an important role in determining the classical simulability of these schemes. For example, the use of mean photon number and second-order correlators in some schemes causes them to be efficiently classically simulable. The role of quantum resources in performance improvement has also often been unclear, with several works finding that apparent gains over classical methods persist even when the photons are entirely distinguishable, and so behave classically~\cite{rambach2025photonic, joly2025harnessing}, although indistinguishable photons have also been demonstrated to give clear gains in other cases~\cite{di2026time}. Careful benchmarking against competitive classical models will therefore be essential to identify datasets on which these methods offer a practical, potentially polynomial, advantage.

\paragraph{Optimisation}

Several approaches for using boson sampling systems for solving discrete optimisation problems have been put forward. A first proposal~\cite{arrazola2018quantum} involved using a Gaussian boson sampler to help solve the problem of finding a submatrix with the largest hafnian from a given complex-valued matrix. This algorithm directly uses the Gaussian boson sampler's ability to sample from an output distribution described by hafnians, and combines it with existing classes of classical optimisation algorithms such as simulated annealing.

An alternative approach for solving more general classes of optimisation problems was independently explored in various works~\cite{banchi_training_2020, bradler_certain_2021, cazalis_gaussian_2024, makarovskiy_binary_2025}. In these methods, given an arbitrary cost function over bit strings, the boson sampling system is used as an ansatz with programmable parameters. These parameters can be the source squeezing or beam splitter parameters. Output samples from the boson sampler are converted to bit strings and used as candidate solutions to the problem. The parameters of the boson sampler are then iteratively trained to produce new sets of candidate bit strings that minimise the cost function. This process is repeated until the bit strings produced by this approach no longer improve on the best solution found. This type of algorithm takes a more black-box approach compared to~\cite{arrazola2018quantum}, but can be applied to more general problem classes. Experimental demonstrations on photonic hardware~\cite{makarovskiy_binary_2025,slysz_solving_2026} show that these black-box approaches can be robust to experimental imperfections, though at problem sizes well within the reach of exact classical solvers.

Further work is required to better understand the types of problems on which these algorithms can yield a practical advantage, and how they can be scaled to large problem sizes. Developing a robust benchmarking framework would help support future work by facilitating evaluations against other quantum and classical solvers. Though some early benchmarking work of photonic quantum optimisation algorithms was performed in~\cite{park_benchmarking_2025}, additional evaluation on standard benchmarks~\cite{koch2025quantum} is required.

\paragraph{Generative models}

Generative machine learning problems are typically sampling problems: given a data distribution in some high-dimensional manifold, train a model to approximately sample from this distribution. Since boson sampling systems also fundamentally solve a sampling problem, it has been suggested that boson sampling could be used to solve some generative modelling problems. Two main approaches that have been proposed are quantum generative adversarial networks (GANs) and quantum circuit Born machines (QCBMs).

In a GAN, a neural network generator maps an initial source distribution to a target data distribution, receiving feedback from a neural network discriminator. In~\cite{wang2023quantum}, a quantum GAN is trained to produce target quantum states using a purely quantum generator and discriminator. In~\cite{sedrakyan2024photonic}, a quantum generator combined with a classical neural network discriminator is trained to produce classical data resembling the MNIST dataset of hand-written digits. While the use of a quantum generator in those studies limited the dataset size, in~\cite{bacarreza2025quantum} a boson sampler is used to provide only the source distribution for a classical GAN architecture, demonstrating scaling to large-scale datasets. This latter approach has been applied to anomaly detection~\cite{kailasanathan2025quantum} and to biology, with demonstration of peptide generation with strong binding to proteins validated by in vitro results~\cite{engdal2026hybrid}. These results have empirically shown improved performance relative to several classical source distributions, including distinguishable photons, on the tasks considered.

In a QCBM, the model distribution is directly given by the measurement output of a quantum circuit, rather than by a classical network transforming quantum samples, and training adjusts the parameters until samples resemble the desired data distribution. A boson sampler with tunable parameters therefore naturally acts as a Born machine, and several schemes for photonic QCBMs have been proposed, with an initial implementation in~\cite{salavrakos2025error}. Such models can moreover be made universal, able in principle to represent any distribution, by enlarging them and combining them with a fixed readout map, although the required model size grows exponentially with the output dimension~\cite{kurkin2026universality}. However, training a QCBM can be challenging in practice, motivating the `train classically, deploy on quantum' approach first proposed for gate-based systems, in which the training loss depends only on expectation values that can be estimated efficiently on a classical computer (\cref{sec:approximating-observables}), while sampling from the trained model on a quantum device may remain classically hard~\cite{recio2025train}. In~\cite{gottlieb2026efficient}, photon-native generative models are trained classically under a maximum mean discrepancy (MMD) loss, with deployment corresponding directly to boson sampling. This is extended to the continuous-variable setting in~\cite{kolarovszki2026generative} through Gaussian bosonic Born machines, whose parameters are trained classically via efficient evaluation of expectation values on Gaussian states.

Several future research directions appear promising. First, identifying the types of dataset that are best suited for these approaches, as well as the features of boson sampling distributions that can lead to a performance improvement, is critical to the development of practical applications. Second, extending generative approaches beyond GANs to more modern machine learning architectures such as flow matching, as proposed for example in~\cite{bacarreza2025quantum}, will be important for matching and possibly outperforming the performance of existing classical machine learning algorithms. Third, for `train classically, deploy on quantum' approaches, classical samplers that reproduce the low-order correlations used in training have recently been shown to closely match the performance of trained quantum models~\cite{crognaletti2026train}; establishing an advantage will therefore require showing that quantum deployment outperforms such classical spoofers on the generative task.

\paragraph{Training a photonic quantum system}

An important ingredient in several quantum machine learning algorithms is the ability to train the parameters of a quantum circuit. Gradient-based training is a common method for doing so, but the gradients cannot in general be computed efficiently classically, and must instead be estimated from measurements on the quantum system. Parameter-shift rules, which estimate gradients by evaluating observables at the output of a photonic circuit at regularly spaced parameter values, have been recently developed for photonics~\cite{facelli2024exact,pappalardo2025photonic,hoch2025variational, trudeau2026parametershift}. Alternatively, gradients of a small circuit can be evaluated using a larger circuit and an ancilla photon~\cite{de2024differentiation}. A downside of these approaches is that, as is the case with qubit-based circuits, gradients must be measured for each trainable parameter, which can be a source of significant overheads.

Quantum machine learning applications are often limited by the presence of barren plateaus, where gradients vanish exponentially and training landscapes become flat. These often arise in qubit-based platforms because circuits expressive enough to implement near-arbitrary unitaries explore the entire exponentially large Hilbert space, over which the expectation values of observables concentrate exponentially around their mean~\cite{larocca2025barren}. Linear optics instead acts linearly on $m$ modes through an $m \times m$ unitary, reaching only a small subset of transformations of the multi-photon Hilbert space (\cref{sec:Linear_Boson_Sampling}), and there is evidence that boson sampling is correspondingly less affected. First, it was recently shown that, for several relevant observables such as photon-number polynomials, photonic quantum circuits are efficiently trainable with the potential for a polynomial advantage over classical simulation methods~\cite{monbroussou2026classical,makarovskiy2026trainability}. Though specific families of qubit-based circuits have been shown to have similar properties~\cite{cerezo2025does}, this is a general property of linear optics. The fast speed of photonic circuits could help unlock this potential for a polynomial advantage. A second source of barren plateaus in matter-based systems is decoherence, which drives states towards the maximally mixed state, making outputs nearly uniform and insensitive to the circuit parameters~\cite{wang2021noise}. Photons, interacting only weakly with their environment, are largely free of this kind of decoherence: their dominant source of noise is loss, which instead drives states towards the vacuum. Lossy photonic systems therefore still produce highly non-uniform outputs, as boson sampling distributions are themselves far from uniform~\cite{aaronson2013bosonsampling}. These theoretical arguments in support of the trainability of photonic quantum circuits are supported by recent experiments that have shown that photonic circuits with hundreds of photons still have expressive cost landscapes~\cite{cimini2025large,gong2025enhanced}.

\subsubsection{Graph theory}
\label{sec: Graph Theory Applications}

An early proposed application of Gaussian boson sampling was to graph problems. When $A$ is the adjacency matrix of a graph, its hafnian counts the number of perfect matchings between the vertices of the graph, giving a natural connection between Gaussian boson sampling and graph problems. The realisation that non-negative matrices can be encoded into a GBS setup quickly led to the suggestion that a GBS machine could be used to estimate the hafnian of a graph's adjacency matrix~\cite{bradler2018gaussian}: the sought-after number of perfect matchings is proportional to the frequency of the event where one photon is measured in each of the detectors. These ideas were later extended to construct a complete set of graph invariants that can be used to solve the graph isomorphism problem, that is, to decide if there exists a permutation matrix $P$ such that two adjacency matrices satisfy $P A P^T = A'$, i.e., if the two matrices represent the same graph up to a relabelling of their vertices~\cite{bradler2018graph}. It was also quickly pointed out that the hafnian of the adjacency matrix of a subset of vertices of a graph can be used as a proxy for the density of edges in the corresponding subset and thus can be used to identify dense subgraphs and cliques~\cite{arrazola2018using}.

Although these early ideas provided impetus for the development of applications of GBS~\cite{bromley_photonic_applications_review_2020,schuld2020measuring,banchi2020molecular}, they rested on the unproven assumption that simulating GBS setups where the adjacency matrix is proportional to a $(0,1)$-matrix, or more generally has non-negative entries, was not feasible using a classical computer. This assumption was already on shaky ground, since efficient classical estimators for such hafnians had already been derived~\cite{rudelson2016hafnians,barvinok2016approximating}. Later on, it was found that the task GBS performs for problems in graph theory -- namely, to \emph{sample} from adjacency matrices proportional to $(0,1)$-matrices or, more generally, non-negative matrices -- can be approximated in polynomial time. For $(0,1)$ matrices this was achieved using Glauber dynamics~\cite{zhang2025efficient}, and for general non-negative matrices using Markov chains~\cite{anand2025simulating}. Thus, even setting aside the fundamental issues of sample complexity and hardware imperfections, all applications of Gaussian boson sampling in which non-negative graphs are encoded into Gaussian states can be simulated classically in polynomial time in the size of the problem.

Some potential for graph applications remains. The efficient classical samplers above require non-negative adjacency matrices~\cite{zhang2025efficient,anand2025simulating}, so graphs with negative or complex edge weights may escape efficient classical simulation. Indeed, a recent demonstration of GBS-based network analysis deliberately used complex-weighted graphs for this reason~\cite{yu2025topological}. Displaced Gaussian states, which bias detection towards chosen vertices by adding a coherent laser-like component to their modes, have also been proposed to boost performance on graph problems, though on non-negative graphs this offers at most a polynomial advantage~\cite{mer2026displacedgaussianbosonsampling}.

New graph-based applications of GBS continue to be proposed, spanning chemistry~\cite{banchi2020molecular,yu2023universal}, network analysis~\cite{yu2025topological} and finance~\cite{lopena2026gaussian}. Such proposals must now demonstrate that their performance cannot be matched by efficient classical methods. The search for such methods is itself valuable, having already produced new quantum-inspired classical algorithms~\cite{oh2024quantum_graph,raghuraman2025gauging}.

\subsubsection{Other applications}

\paragraph{Cryptography}
The computational complexity of boson sampling makes it naturally appealing to applications in cryptography. The most prominent proposals rely on using coarse-grained boson sampling: dividing the boson sampling outcomes into bins and estimating the probability of a sample falling into each bin. Coarse-graining aims to avoid the exponentially growing sampling requirements of estimating single output probabilities.
Determining which bin is most likely for a given input state and beam splitter configuration has thus been proposed as a cryptographic one-way function~\cite{Decision_problems_w_BosonSampling,BS_one_way_function}, and experimentally demonstrated~\cite{Experimental_one_way_function}. This function is expected not to be invertible except by exponentially costly brute force, making it robust to attacks, while remaining computationally efficient to evaluate with an appropriate boson sampler. Related proposals use this cryptographic scheme for implementing a hash function~\cite{quantum_hash_function} and a proof-of-work protocol~\cite{BosonSampling_Proof_of_Work}.

However, efficient classical algorithms have recently been developed for estimating coarse-grained boson sampling probabilities for certain binning regimes (see \cref{sec:approximating-observables}). Grouping photon numbers across multiple modes~\cite{Validation_From_Binning,Dellios_grouped_count_probs_2025,drummond2022simulating}, and more generally binning by linear functions $\underline{n} \cdot \underline{\omega}$ of the measured photon numbers~\cite{Oh_2024_MVS,Lim_Oh_2025_LON,seron_efficient_2026}, have both been shown to admit efficient classical simulation. These linear functions include previous proposals such as generalised molecular vibronic spectroscopy (see \cref{sec: chemistry applications}) and lexicographic orderings~\cite{Decision_problems_w_BosonSampling}. It has also been recently shown that a random choice of coarse-graining and circuit initialisation almost always leads to an exponential sampling requirement for distinguishing the size of different bins, due to exponential concentration of the bin probabilities, the same effect that underlies barren plateaus~\cite{makarovskiy2026trainability}. It remains an open question whether effective cryptographic schemes can be developed that overcome these limitations.

\paragraph{Point processes}
In probability theory, a point process involves randomly drawing a collection of points from an underlying space according to a specified probability distribution~\cite{daley2006introduction}. Of particular interest are \emph{matrix point processes}, in which the probability of observing a selection of points is given by a function applied to the corresponding submatrix of a fixed \textit{kernel matrix}. Matrix point processes governed by determinants~\cite{borodin2009determinantal} find applications in machine learning and statistical modelling, due to their efficient classical implementability and point-scattering properties~\cite{kulesza2012determinantal, bardenet2017few, bardenet2019montecarlodeterminantalpoint}. More generally, matrix point processes governed by permanents, hafnians, pfaffians, and immanants have attracted significant theoretical interest~\cite{EISENBAUM20091401, permanental_processes, fitzgerald2022pfallian, Garrod2020pfallians, DIACONIS2000305immanantprocesses, alshehri2022hafnian}, but as of yet have had fewer practical applications developed, in part due to the computational complexity of sampling from these processes classically. 

Point processes governed by hafnians and torontonians are naturally generated by Gaussian boson sampling~\cite{jahangiri_point_processes_2020}. Their statistical properties, particularly the clustering of points, and implementation have been studied in~\cite{jahangiri_point_processes_2020, bromley_photonic_applications_review_2020}. These studies have suggested that sampling from such clustered distributions could be useful in applications where one wishes to select correlated points, such as choosing assets from financial datasets.

\paragraph{Monte Carlo integration} 
Recent works have explored using the output statistics of a boson sampler as a resource for Monte Carlo integration methods.  A first approach demonstrated in~\cite{single_photon_integration_2025} estimates certain physical first-order energy corrections in perturbation theory as an expectation value over a boson sampling distribution. It remains an open question to find other quantities of interest in physics, quantum chemistry, or graph theory that can be expressed as expectation values over distributions of the hafnians or permanents arising in the boson sampling distribution.

A second approach leverages Isserlis' theorem, which establishes the equivalence between the moments of a multivariate normal distribution and the hafnians of submatrices of its covariance matrix. By appropriately parameterising a Gaussian boson sampler, one can sample from a distribution proportional to the squares of these hafnians. This allows for the estimation of a Gaussian-weighted integral by summing the square roots of scaled output probabilities~\cite{andersen_estimating_2025, andersen_using_2025}. Compared to classical Monte Carlo integration via direct sampling from the multivariate normal distribution, this approach achieves a constant-factor reduction in the number of samples required to build an estimate of a given error for a large proportion of integrals~\cite{andersen_using_2025}. Theoretical results guarantee that there exist problem instances where this reduction scales exponentially with the number of modes (the dimension of the Gaussian variable being integrated over)~\cite{andersen_estimating_2025}.

Both integral estimation methods accumulate contributions from the probabilities of all possible outcomes, avoiding the intractability of directly estimating individual output probabilities with a boson sampler. However, rigorous guarantees of quantum advantage have yet to be established, and benchmarking against state-of-the-art classical methods remains to be done.

\section{Emerging paradigms}
\label{sec:future-paradigms}

Photonic implementations of linear boson sampling have grown to operate at scales arguably exceeding classical capabilities, but central challenges remain in moving large-scale sampling experiments towards useful applications beyond the reach of classical methods, and overcoming the experimental imperfections that can be exploited for efficient classical simulation. One route to meeting both, and ultimately to taking photonic quantum computing beyond the near term, is to introduce an effective interaction between photons beyond what static beam splitters and phase shifters can provide. Two leading mechanisms for implementing this interaction are adaptive circuitry, in which photon measurements on some modes determine how the circuit then acts on the rest, and physical nonlinearities, in which photons interact directly through a medium whose response depends on the number of photons present. Either mechanism can underpin architectures for large-scale fault-tolerant photonic quantum computing~\cite{knill2001scheme,bartolucci_fusion-based_2023,ostmann2026nonlinear}. Industrial efforts towards fault tolerance using these mechanisms are now well under way~\cite{aghaee_rad_scaling_2025,psiquantum2025manufacturable}. Even so, the component performance they demand, above all in loss, places such machines beyond near-term reach.

A natural next step for the field that leverages the current state of the art in boson sampling and works towards the long-term requirements for fault tolerance involves progressively integrating adaptive and nonlinear components into boson sampling architectures. Adding feedforward steps and nonlinear elements changes the classical simulation complexity of a boson sampling system~\cite{Oh_Lim_2025_adaptive,spagnolo2023nonlinear}. These mechanisms also enlarge the set of transformations the hardware can implement. This creates opportunities for new applications and for more robust demonstrations of
quantum advantage well before fault tolerance is reached. In the following, we review recent developments in adaptive (\cref{sec: Adaptive}) and nonlinear (\cref{sec: nonlinear}) boson sampling. In \cref{sec: roadmap}, we discuss the requirements for bridging the gap between the current state of the art involving boson sampling with a small number of nonlinear components and future large-scale, fault-tolerant universal photonic quantum computers.

\subsection{Adaptive boson sampling}
\label{sec: Adaptive}

\begin{figure}[h!]
    \centering
    \includegraphics[width=0.9\linewidth]{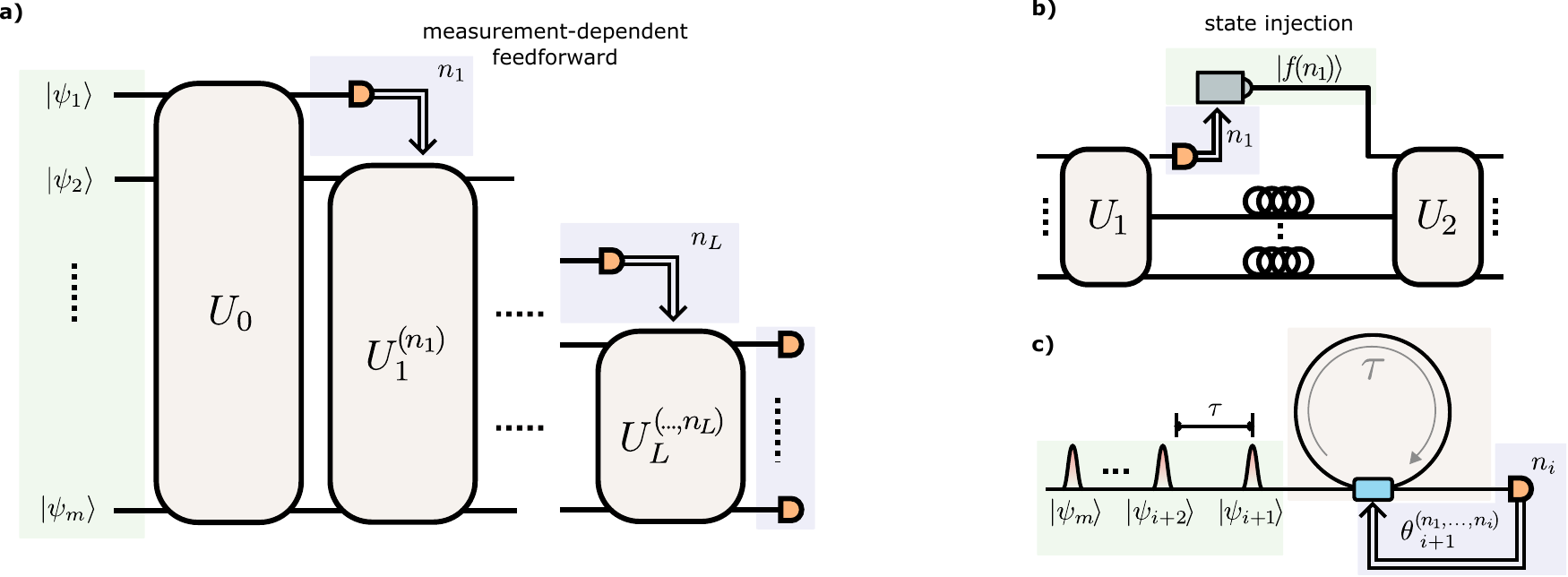}
    \caption{\textbf{Adaptive schemes.} \textbf{a)} General feedforward scheme where per-mode measurements are used to determine the subsequent linear-optical transformation applied to the circuit. \textbf{b)} State-injection adaptivity, where states are injected according to a mid-circuit measurement outcome. We illustrate delay lines necessary to allow sufficient time for measurement processing and conditional state injection in experimental adaptive architectures. \textbf{c)} Feedforward adaptivity based on temporal modes, where the physical loops natively implement the required time delays.}
    \label{fig:ALO_scheme}
\end{figure}

In adaptive boson sampling, the outcomes of intermediate measurements on a subset of modes are used to modify the rest of the computation. This is the photonic counterpart of dynamic circuits in gate-based quantum computing, in which mid-circuit measurements and feedforward condition later gates depending on earlier outcomes~\cite{corcoles2021exploiting}. In its most general form, \emph{feedforward adaptivity}, one or more modes are measured during the computation and the outcomes are used to reprogram a subsequent linear-optical unitary  applied to the remaining, still-unmeasured photons. With enough ancilla photons and rounds of feedforward this scheme is universal for quantum computation, as in the KLM scheme discussed in \cref{sec: roadmap}, but only for qubits encoded by the photons; it does not directly implement arbitrary unitaries in the Fock space. Both chip-based implementations and loop-based schemes have been proposed. Chip-based implementations (\cref{fig:ALO_scheme}a) support more extensive reconfigurability but the main challenge is the time needed to reprogram the circuit after each measurement. Programmable photonic chips are most commonly reconfigured with thermo-optic phase shifters, which are low-loss but slow, taking hundreds of microseconds to milliseconds per reconfiguration~\cite{calvarese_strategies_2022,taballione_20-mode_2023}. The unmeasured photons must be delayed throughout this time. For millisecond reconfiguration, this corresponds to hundreds of kilometres of optical fibre, introducing substantial loss and synchronisation challenges. Time-bin architectures with fast phase modulators (\cref{fig:ALO_scheme}c) are natural candidates for feedforward adaptivity, because the loop itself provides the delay without additional delay lines. However, these architectures support a more limited set of unitary transformations.

Other variations of adaptive boson sampling have been proposed that can provide theoretical and experimental benefits. In the \emph{state-injection adaptivity} scheme, illustrated in \cref{fig:ALO_scheme}b, the measurement outcome is used to inject a state that can be prepared in advance using preset parameters~\cite{monbroussou_toward_2025}. The new state is injected into the modes that were measured, so the total number of modes remains constant. Experimentally, state injection only requires a fast switch to route a pre-prepared state, rather than reprogramming the whole interferometer, so this scheme is more naturally suited to boson sampling architectures based on integrated photonic circuits~\cite{thomas_noise_2025, memeo_micro-opto-mechanical_2024}. In addition, while there is no proof that state injection can bring universality to linear-optical platforms, it supports operations that feedforward without ancillary photons cannot achieve, such as operations that preserve the total photon number, described in \cref{subsec:ALO_Applications}.

\subsubsection{Simulation complexity}
Simulating adaptive boson sampling is expected to be harder than simulating linear boson sampling. In specific configurations such as the KLM scheme~\cite{knill2001scheme}, adaptive measurement and feedforward can be used to achieve quantum computational universality, which is likely to escape all classical simulation techniques. However, it remains unclear where the boundary with efficient classical simulation lies for near-term boson sampling schemes based on adaptive measurements. 

A first way of approaching the classical simulability of adaptive boson sampling is to consider how the complexity of boson sampling grows with each additional layer of adaptivity. \Cref{fig:ALO_scheme}a illustrates the theoretical framework, with $L$ layers of adaptive measurements controlling subsequent linear-optical transformations. Such a scheme has been studied for Gaussian circuits interleaved with either photon-number or Gaussian measurements whose outcomes control subsequent Gaussian operations~\cite{Oh_Lim_2025_adaptive}. These results distinguish sampling from the observable estimation problem. 
Sampling from adaptive Gaussian circuits with Gaussian output measurements remains efficiently classically simulable when the input state is Gaussian and at most $\cO(\log m)$ modes undergo adaptive photon-number measurements. For expectation values, the regime of classical tractability is different. Additive-error estimates of suitably bounded product observables can be computed efficiently for arbitrary product input states, provided the number of adaptive measurements is constant, whether these are Gaussian or photon-number-resolving. Similarly, for adaptive circuits with single-photon input states, estimating the output probability to additive error remains classically efficient when the number of adaptive steps is of the order $\cO(\log m)$, but the known classical algorithms become inefficient with $\cO(m)$ steps of adaptive operations~\cite{chabaud_quantum_2021}.

A second approach involves extending existing simulation methods for linear boson sampling to the adaptive case. GBS chain-rule samplers~\cite{quesada_ExactsimulationGaussian_2020} can be extended to the adaptive regime: modes are sampled one at a time, and the unitary selected by each mid-circuit outcome is applied before the next measurement step~\cite{Oh_Lim_2025_adaptive}. With photon counting at the output, this retains the $\cO(n^{3}2^{n})$ complexity of the non-adaptive sampler, up to mode-dependent polynomial factors. For non-adaptive GBS, virtual heterodyne measurements reduce this complexity to $\cO(n^{3}2^{n/2})$ by ensuring that only pure-state loop-hafnians are evaluated~\cite{bulmer2022boundary,quadratic_speedup_quesada}. Whether this speedup extends to adaptive feedforward remains open, since the auxiliary heterodyne variables must remain compatible with the interferometer selected by each physical measurement outcome. Unlike for GBS, chain rule sampling for single-photon boson sampling calculates marginal probabilities photon-by-photon rather than mode-by-mode~\cite{Cliffords2018}. This means that these methods cannot generally be simply modified for adaptive operations in the same way. However, if the number of adaptively measured modes is logarithmic in the size of the circuit, a chain-rule sampler can be adapted to add only polynomial overhead: the mid-circuit measurement outcomes are first sampled from their exact probabilities, and the single-photon chain rule is then run through the circuit these outcomes select, restarting if a further photon lands in one of the previously measured modes~\cite{senellart2026exact}. State-vector simulation algorithms that sequentially measure modes are also a natural candidate for simulating adaptive circuits. Each mode is measured once all beam splitters in its causal cone have been applied, so subsequent beam splitters can be conditioned on these outcomes without increasing the size of the state that must be stored, which makes this approach particularly well suited to shallow circuits~\cite{Novak2025boundariesquantum}.

An exact strong simulator for noisy adaptive linear-optical circuits was introduced in~\cite{brugiere_fast_2025}. The method represents amplitudes as coefficients of a multivariate polynomial and traverses a lattice of intermediate derivatives, requiring $\cO(2^n)$ memory for $n$ photons. It incorporates feedforward by updating the interferometer after measurements and also supports loss, partial distinguishability, and multi-photon emission. Although still exponential, it offers a favourable time--memory trade-off and adds adaptivity with little overhead relative to the underlying strong simulation.

\subsubsection{Applications}\label{subsec:ALO_Applications}

The wider class of transformations accessible to adaptive boson sampling creates additional opportunities for near-term applications before fault tolerance. A first opportunity lies in potentially increased expressivity of quantum machine learning schemes that are based on boson sampling. This is motivated, for example, by work showing how heralding enlarges the set of evolutions accessible to linear optics alone~\cite{francalanci_local_2026}, building on an earlier geometric approach~\cite{mamon_orbit_2025}. This result complements analyses of heralded state preparation such as photon catalysis~\cite{aralov_catalysis_2026}, and applies directly to adaptive boson sampling. A quantum support vector machine algorithm that makes use of adaptivity has already been experimentally demonstrated~\cite{hoch_quantum_2025}, in a scheme where adaptivity is emulated using a postselection technique. 

Because the injected photons replace the measured ones, adaptive state injection keeps the total photon number fixed, so the computation stays within a single photon-number subspace. This makes it a natural fit for the subspace-preserving algorithms often used in qubit-based quantum machine learning~\cite{larocca_group-invariant_2022, landman_quantum_2022, ragone_lie_2024, Fontana_2024}, which restrict the evolution to a small subspace, for example to respect symmetries or to avoid barren plateaus (\cref{sec:machine-learning}). Subspace-preserving quantum convolutional neural networks~\cite{monbroussou_subspace_2025} have been extended to the adaptive linear-optical setting~\cite{monbroussou_photonic_2025}, where the pooling layers rely on state injection. 

Adaptivity would also allow quantum reservoir computing methods to incorporate feedback mechanisms~\cite{zhu2025minimalistic}. Other applications that make use of adaptivity include cryptographic primitives such as a cheat-sensitive quantum weak coin flipping procedure~\cite{neves_experimental_2023}, as well as quantum communications~\cite{ma_quantum_2012}.

\subsubsection{Experiments}\label{subsec:ALO_Experiments}

Experimental implementations of adaptive operations require a photon to be detected and the outcome processed, and subsequent optical elements to be reconfigured accordingly, while as-yet unmeasured photons are held in delay. The first challenge in implementation is delaying these photons for long enough for the adaptive reprogramming to finish. Delaying photons in fibre requires roughly 200m of optical fibre per microsecond of required delay, with photon loss compounding over the long traversal.

Fast feedforward based on the electro-optic (Pockels) effect has been available in bulk optics for over two decades~\cite{sciarrino_realization_2006,bohi_implementation_2007}, while a wider range of switching technologies has since been developed, including opto-ceramic switches~\cite{collins_integrated_2013,hoggarth_resource-efficient_2017}, integrated electro-optic switches~\cite{meany_hybrid_2014,mendoza_active_2016} and phase modulators within interferometers~\cite{mikova_increasing_2012}. The lowest-latency photonic feedforward to date, 23\,ns, was demonstrated by co-locating a nanowire detector, electronics and an electro-optic modulator below 4\,K~\cite{thiele_cryogenic_2025}, though scaling this would require much of the optics to be cryogenically cooled. Much of this switching development has been driven by multiplexed single-photon sources, in which detecting one photon of a pair heralds its partner, which is then actively switched in space~\cite{collins_integrated_2013}, time~\cite{kaneda_high-efficiency_2019} or frequency~\cite{hiemstra2020pure} into a fixed output mode. Feedforward on single photons is therefore well established, and real-time switching of this kind now operates at scale in modular architectures aimed at fault tolerance~\cite{aghaee_rad_scaling_2025}.

Reconfiguring an entire programmable interferometer, rather than a single switch, remains a challenge. Thermo-optic phase shifters, the standard tunable element in programmable chips, typically reconfigure at kHz rates~\cite{taballione_20-mode_2023}. More optimised designs have been shown to reach the tens-of-microseconds scale, but these approaches suffer challenges with power dissipation~\cite{calvarese_strategies_2022}. Piezoelectric phase shifters can be considerably faster, switching in microseconds or less~\cite{humphreys2014strain,stanfield2019cmos}, but have their own drawbacks: large phase shifts require long devices that add propagation loss~\cite{tian_piezoelectric_2024}, and mechanical vibrations can limit how quickly they can be switched again~\cite{humphreys2014strain}. Electro-optic phase shifters in thin-film lithium niobate are faster still: low-loss circuits programmable at gigahertz speeds have been driven by quantum-dot single photons, but so far only at the scale of a few modes~\cite{sund2023high}.

While these constraints have so far limited experimental demonstrations of adaptive linear optics, the interest in studying this regime has led to a postselection workaround being employed~\cite{hoch_quantum_2025, monbroussou_photonic_2025, rodari_beyond_2026}. Each unitary the adaptive circuit could apply is implemented in turn, and only the samples showing the measurement pattern that would have triggered it are kept, giving a proxy for the statistics of a true adaptive sampler. Because only the runs matching each conditional setting are retained, this method carries a large sampling overhead, which would preclude it from being a scalable regime in and of itself.

True adaptive protocols have been implemented at small scales.  A cheat-sensitive quantum coin flip protocol used a photon measurement outcome to trigger a fast optical switch acting on another photon~\cite{neves_experimental_2023}. More recently, the first adaptive boson sampling experiment with genuine real-time feedforward was reported~\cite{rodari_beyond_2026}, together with methods for witnessing dynamics beyond linear optics, which provided evidence that the prepared states lie beyond the reach of linear optics acting on single-photon inputs. Due to the challenges outlined previously, the real-time demonstration was limited to three photons on an 8-mode chip, where the measurement of one photon sets the phase applied by an off-chip electro-optic modulator to the remaining two-photon state.

The challenges in scaling adaptive protocols are clear: adaptive operations require fast, measurement-conditioned reconfiguration of optical components, while unmeasured photons are held in delay.  Existing approaches face significant trade-offs between latency and the introduction of loss and poor programmability. Scaling such demonstrations to larger circuits will therefore require switches that combine low latency with low loss and can be integrated into programmable interferometers.

\subsection{Nonlinear boson sampling}
\label{sec: nonlinear}

Standard boson sampling is restricted to transformations allowed by passive linear optics: these transformations are applied to each photon individually and multi-photon correlations arise through interference patterns. Adaptive operations (\cref{sec: Adaptive}) use intermediate measurements and feedforward to induce an effective transformation that no longer acts linearly on the mode creation operators, going beyond passive linear evolution. Nonlinear optical elements instead go beyond linear optics directly, inducing transformations that act differently depending on the number of photons present, such as a phase shift on a mode that depends on the number of photons occupying it. Such transformations let us enter a regime referred to as nonlinear boson sampling.

In this section, we focus on the model outlined in~\cite{spagnolo2023nonlinear, steinbrecher2019QONN}, which has become pre-eminent. The guiding principle is to introduce simple nonlinear photonic gates into an otherwise linear boson sampling model in a step-wise fashion, analysing differences in the output distribution, computational capabilities, and classical simulation complexity of the resulting model. The original proposal~\cite{spagnolo2023nonlinear} involves the introduction of a single nonlinear gate in-between two layers of linear-optical interferometers implementing universal (linear-optical) transformations (see \cref{fig:nonlinear}). The standard nonlinear element to consider is a simple generalisation of a phase shifter, the single-mode nonlinear phase shift gate, where the shift applied depends quadratically on the number of photons present $\hat{U}_{\mathrm{nlp}} = \exp(-i \hat{n}^2_{x} \phi)$. This choice corresponds to the Kerr effect, the standard photon-number-conserving optical nonlinearity, which arises in nonlinear optical materials~\cite{chang2014quantum}. Two-mode cross-Kerr interactions, $\exp(-i \phi \hat{n}_x \hat{n}_y)$, in which the phase depends on the product of the photon numbers in two modes, are also considered, though less often. They arise from cross-phase modulation in a nonlinear material and, acting on single photons, can be used to implement controlled quantum gates~\cite{milburn1989quantum}. 

\subsubsection{Simulation complexity}
\label{sec: nonlinear-complexity}
A key question is how the introduction of nonlinear elements affects the simulation complexity of boson sampling. This can be analysed in two complementary ways. The first involves devising a linear-optical simulation of the nonlinear process, and using its complexity, suitably defined, as a proxy for the complexity of the nonlinear boson sampling experiment itself. The second strategy involves adapting classical algorithms for the simulation of linear boson sampling (see \cref{sec:simulation_methods} above) for the simulation of this nonlinear process. Here, we review these two ideas in turn, before turning to nonlinear circuits with Gaussian inputs.

\begin{figure}[h!]
    \centering
    \includegraphics[width=0.9\linewidth]{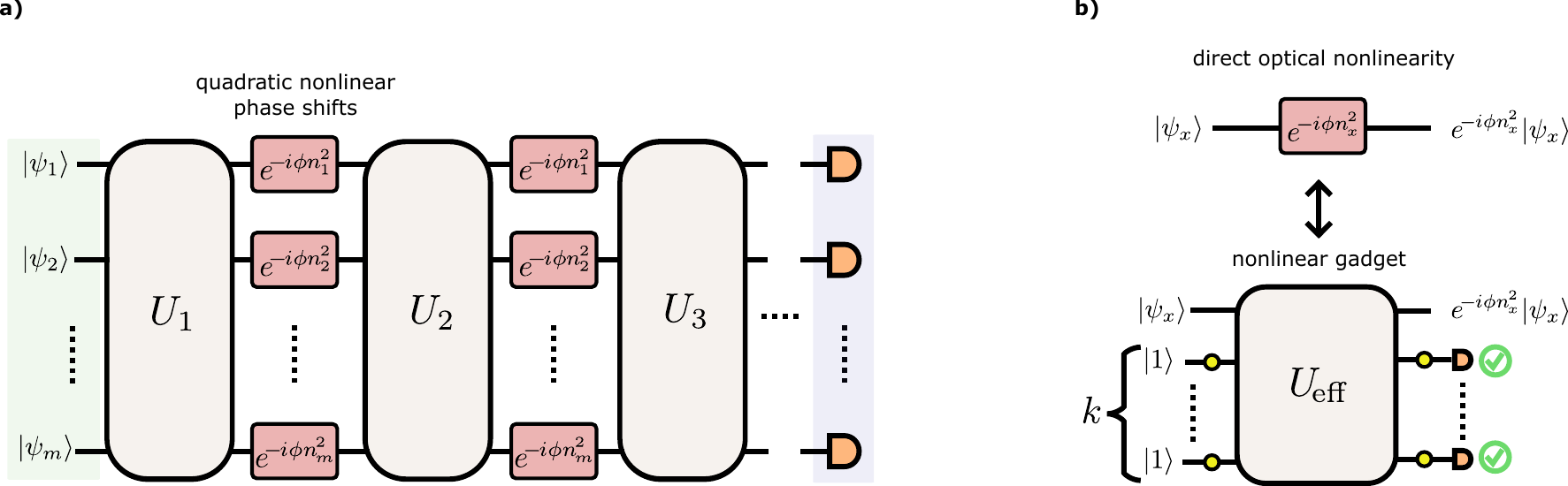}
    \caption{\textbf{Nonlinear boson sampling.} \textbf{a)} Nonlinear boson sampling circuit, following the schemes of~\cite{spagnolo2023nonlinear, steinbrecher2019QONN}: linear interferometers $U_i$ alternate with nonlinear layers. These layers are usually taken to be single-mode, photon-number-dependent phase shifts, but the general scheme also allows multi-mode nonlinear operations $\mathcal{N}$. \textbf{b)} A nonlinear transformation can be implemented probabilistically with a linear-optical gadget. Any transformation acting on up to $k$ photons can be realised by a suitable choice of unitary together with ancilla photons, heralded by postselecting on one photon per ancilla output mode.}
    \label{fig:nonlinear}
\end{figure}

\paragraph{Nonlinear gadgets}
Nonlinear photonic gates can be probabilistically implemented by postselecting on outcomes in linear optics~\cite{scheel03}. For the nonlinear phase shift gate, this involves inserting a suitably designed auxiliary linear-optical circuit, called a \textit{nonlinear gadget}, capable of effectively implementing the nonlinear gate dynamics on up to $k$ photons~\cite{spagnolo2023nonlinear}. The gadget features auxiliary photons and postselection conditioned on certain measurement outcomes that preserve the original number of photons (\cref{fig:nonlinear}b). This results in a probabilistic simulation of the nonlinear gate, whose success is heralded by certain detection events. In~\cite{spagnolo2023nonlinear}, explicit linear-optical simulations were obtained for a single nonlinear phase shift gate acting on up to $k=4$ photons. A similar approach was also verified experimentally in~\cite{costanzo2017}, where Kerr nonlinearities were simulated by sequences of postselection-based single-photon additions and subtractions. 

With this method, a perfect simulation of the nonlinear phase shift gate acting on up to $k$ photons requires $k$ auxiliary photons, so it is important to choose a cutoff $k$ for the maximum number of photons the nonlinear gate may be required to act on. Moreover, designing a circuit gadget that simulates the nonlinear phase shift gate on up to $k$ photons is itself a computationally intensive task, as its complexity requires the evaluation of permanents of $k \times k$ matrices. Given the probabilistic nature of this simulation, it is natural to ask whether gadgets with optimal success probability can be found. This was addressed numerically: even for a cutoff of $k=4$, the best gadget found for a $\phi=\pi/2$ nonlinear phase shift succeeds with probability only $\approx 0.008$~\cite{spagnolo2023nonlinear}. Since the success probability multiplies with each gadget, it decays exponentially with the number of nonlinear gates, making such gadgets a tool for complexity analysis rather than a scalable route to experimental implementation.

If the single nonlinear phase shift gate is connected to all $n$ photons, its exact simulation with the linear-optical gadget requires simulating a $2n$-photon linear boson sampling experiment. This can be done with chain rule or metropolised independence sampling algorithms which can natively sample from only the required postselected outcomes. However, in the dilute regime where $n^2 \ll m$, the bosonic birthday paradox implies that more than two photons rarely occupy the same mode, so a small cutoff $k = 2$ suffices~\cite{arkhipov2012}. Outside this regime, or when the number of nonlinearities $L$ is large, gadgets become inefficient: the number of auxiliary photons grows as $Lk$, leading to an exponential blowup in simulation runtime. We next review methods that potentially avoid this by simulating nonlinear gates directly.

\paragraph{Direct simulation}
The output state of a nonlinear boson sampler can be derived by successively evolving the input through the linear interferometers, and applying the nonlinear layers to the intermediate Fock states. Calculating the amplitudes of the resulting state directly then gives a closed-form expression of output amplitudes in terms of a sum over $\binom{n+m-1}{n}$ intermediate states at each nonlinear layer, with each term a product of permanents of $n\times n$ matrices. Exact direct calculation of output probabilities is therefore exponentially slower than for linear boson sampling, where a single permanent suffices. This large jump in the complexity of calculating a single output probability makes the chain-rule and MIS samplers discussed in \cref{sec:ideal-sim} lose much of their appeal. 

One possible alternative involves considering that each nonlinear phase shift acts on at most $n$ photons, so it can be written as a sum of at most $n$ linear phase shifts, and the output state of the nonlinear boson sampler becomes a superposition of the outputs of linear circuits. A chain-rule sampler can then propose an outcome from one of these linear interferometers chosen at random, and use rejection sampling to restore the interference between them, which yields exact samples~\cite{senellart2026exact}. Since the number of linear circuits multiplies with each nonlinear element, the overhead over linear boson sampling remains polynomial only when the number of nonlinear elements is at most logarithmic in $n$.

For shallow circuits, a more appealing method is state-vector simulators that act component-by-component: the input state is evolved by applying beam splitters one at a time, and a nonlinear phase gate, being diagonal in the Fock basis, simply multiplies each basis-state amplitude by a phase. The memory bounds derived for state-vector simulation of shallow linear circuits, where intermediate state-collapse by measurement keeps the occupied part of the Fock space small, therefore still hold when nonlinear phase gates are added~\cite{Novak2025boundariesquantum}. The same reasoning applies to other strong-simulation methods that track photon occupations explicitly. In the Feynman-path approach, a path is an assignment of occupation numbers to all the intermediate modes connecting beam splitters in the circuit; a photon-number-preserving nonlinear phase gate multiplies each path amplitude by a phase without changing the number of paths, so simulation cost remains the same~\cite{Balthazar26}.

\paragraph{Gaussian circuits}

While the original proposals for nonlinear boson sampling focus on the single-photon regime, work has also addressed the classical complexity of nonlinear circuits with Gaussian input states. In~\cite{bressanini2022} the authors investigate how a classical simulation method based on positive phase-space representations~\cite{rahimi-keshari2016} performs on a Gaussian boson sampling device with some inserted nonlinearities. It was found that adding single-mode nonlinearities at the input to a Gaussian boson sampling device can make their hardness more robust to loss and imperfect detectors, at least viewed through a phase-space simulation scheme.

Nonlinear Gaussian circuits have also been investigated in which the measurements, as well as the inputs, are Gaussian. With linear optics alone, such a setup is efficiently classically simulable. In~\cite{jabbour2025} the authors provide evidence that one or two layers of nonlinearity, as the only non-Gaussian transformations in such a circuit, raise the complexity of the regime to that of standard Gaussian boson sampling: computing transition amplitudes (one layer) or probabilities (two layers) to exponentially small additive error is as hard as computing Gaussian boson sampling probabilities. This is also extended to an argument for the hardness of exact sampling, but the experimentally relevant hardness of approximate sampling is left open. The goal of this model is not interpolating between boson sampling and universal quantum computation, which was the motivation of~\cite{spagnolo2023nonlinear}, but rather starting from a classically simulable scenario and raising its complexity to the point where it is no longer efficient to simulate.

Further to exact complexity results, classical simulation methods have also been developed for this regime. A key ingredient is noting that a nonlinear phase shift by a rational multiple $\pi \cdot p/q$ can be written out as a linear sum of $q$ linear phase shifters. This mirrors the decomposition used for single-photon simulations, but holds without requiring a fixed photon number. A circuit consisting of Gaussian operations and $L$ nonlinear phase shifts produces a state that can be written as a superposition of $q^L$ Gaussian states. Gaussian measurements can still be simulated efficiently on this state, since their outcome amplitudes reduce to sums of $q^L$ Gaussian overlaps, each computable in polynomial time~\cite{upreti2026exponentially}. Logarithmically many $L$ nonlinear phase shifts are therefore insufficient to raise the complexity of such a Gaussian circuit, whereas one layer of nonlinear phase shifts acting on every mode is enough to do so~\cite{jabbour2025}.

\subparagraph{}Initial exploration of the complexity of nonlinear boson sampling has shown that even shallow nonlinear circuits can significantly increase the complexity of the boson sampling problem. Many questions nevertheless remain open. In particular, there are no rigorous results on how much a small number of nonlinear elements raises the complexity of approximate sampling, the experimentally relevant task. This intermediate regime lies between linear boson sampling, which is believed to be hard to simulate but is not universal, and universal quantum computation, which is reached once polynomially many layers of nonlinearity are interleaved with linear optics. Simulation methods that specifically exploit the structure of nonlinear phase-shift gates also remain largely unexplored. For example, tensor-network methods, which have become one of the key classical simulation techniques for linear boson sampling, have shown initial promise for nonlinear quantum optics~\cite{yanagimoto2021}, but have yet to be extended to boson sampling circuits. Particularly relevant questions for applications include which unitary transformations each additional layer of nonlinearity makes accessible, and which gate-based applications nonlinear boson samplers can reach before full universality.

\subsubsection{Applications}
Nonlinear elements extend the range of transformations available to near-term photonic systems. Until universal gate-based routines become feasible, the most promise lies in applications native to the hardware itself. Here, we review two such areas currently being explored: machine learning and molecular simulation.

\paragraph{Machine learning}

Quantum optical neural networks (QONNs) were first proposed as photonic analogues of classical neural networks~\cite{steinbrecher2019QONN,steinbrecher2019QONN_Thesis}, where the linear-optical transformations are counterparts to linear layers, and optical nonlinearities have the role of activation functions. Unlike the linear-optical models of \cref{sec:machine-learning}, they therefore include genuine activation functions. As with classical neural networks, this alternating architecture avoids the parameter redundancy that otherwise arises in composing linear transformations. Crucially, analogously to how classical neural networks can approximate arbitrary functions with sufficiently many layers, sufficiently deep QONNs can implement arbitrary unitary transformations across the Fock space of a fixed number of photons~\cite{spagnolo2023nonlinear, oszmaniec2017universal}, meaning that any target photonic transformation can, in principle, be approximated through appropriate training of a sufficiently deep network.

Training QONNs has been explored for implementing tasks beyond the reach of linear optics, including quantum cloning, resource state preparation, and quantum simulation~\cite{steinbrecher2019QONN, basani2025universal, stanev2023QONN_Cloning}. Preliminary proposals have also considered using the expressive power of QONNs in image recognition schemes~\cite{Parthasarathy2021_Convolutional_QONN,zhu2025quantum}. However, the trainability of quantum optical neural networks requires further study. Indeed, the universality of sufficiently deep networks suggests the presence of barren plateaus, precluding efficient training~\cite{larocca2025barren}. Moreover, deep QONNs present practical hardware challenges due to compounding circuit loss; shallow regimes potentially more suited for scalability remain largely unexplored. Training can compensate for many hardware imperfections, such as imperfect beam splitters and weak nonlinearities, but photon loss still limits performance~\cite{Ewaniuk_ImperfectQONNs}. Protecting against loss requires error correction: simulations have shown that QONNs can be trained to encode and operate on bosonic codes that protect against photon loss~\cite{basani2025universal}, though the resource overheads of this remain to be quantified.

\paragraph{Chemistry}
As we review in \cref{sec: chemistry applications}, initial promise for calculating molecular vibronic spectra and simulating vibrational dynamics with linear photonics was dampened by the development of efficient quantum-inspired classical algorithms. These proposals did however note molecular effects that require nonlinear transformations to simulate. Molecular vibronic spectra with anharmonic potentials require nonlinear operations, and the corresponding observables lie outside the scope of current quantum-inspired classical algorithms, which assume harmonic potentials~\cite{Oh_2024_MVS}. The same applies to the simulation of vibrational dynamics, where anharmonic effects require interactions between photons mediated by nonlinear elements~\cite{sparrow2018simulating}. This application has recently been demonstrated in the first experimental implementation of nonlinear boson sampling, simulating the anharmonic evolution of two vibrational excitations in H$_2$O~\cite{nielsen2025}.

\subsubsection{Experiments}
\label{sec: nonlinear-experiments}
One of the key properties of photons that makes them appealing as carriers of quantum information is their weak interaction with their surroundings and with each other. Boson samplers exploit this property, as the complexity of their output state arises solely through multi-photon interference. The implementation of interactions between photons instead requires mediation by a suitable material with a large nonlinear response: one where the material's response to light contains, beyond the usual linear term, higher-order terms in the strength of the light field. These terms make the optical properties of the material, such as its refractive index, depend on the intensity of the light, so that two photons are affected differently than one. Because the field associated with a single photon is extremely weak, this nonlinear response is negligibly small at the single-photon level in conventional materials.

A range of approaches has been explored over the past two decades to overcome this challenge~\cite{chang2014quantum, kala2025opportunities}. Photon--photon interactions mediated by Rydberg atomic ensembles have demonstrated conditional photon--photon gates, although their efficiency in maintaining the survival of photons remains low, at around 40\%~\cite{tiarks2019photon, stolz2022quantum}. Single atoms coupled to high-finesse optical cavities have reached the full $\pi$ shift and realised a deterministic photon--photon gate, but trapping and coupling individual atoms is experimentally demanding, and optical losses limited the overall gate efficiency to around 5\%~\cite{volz2014nonlinear, hacker2016photon}. Quantum dots, which are more readily integrated into photonic chips, have also demonstrated nonlinear phase shifts at the few-photon level; however, the phases achieved so far remain a fraction of the maximal $\pi$ shift~\cite{staunstrup2024direct,nielsen2025}. Theoretical no-go results have also shown that strong photon--photon interactions can distort the photons' wavepackets~\cite{Shapiro2006Kerr, gea2010impossibility}, increasing distinguishability which introduces errors for universal gate-based schemes, and reduces the interference on which classical hardness relies. Several approaches have been proposed to mitigate such distortions~\cite{brod2016passive, combes2018two, chudzicki2013deterministic, heuck2020photon}, but it remains an open question whether such nonlinear interactions at the single-photon level are viable and scalable.

A first proof-of-principle demonstration of nonlinear boson sampling has integrated a physical nonlinear element between programmable linear-optical interferometers. In~\cite{nielsen2025}, the authors report an experiment consisting of two fully configurable two-mode interferometers placed to either side of a single-mode nonlinear phase shift. The Kerr-type nonlinearity is implemented physically by a quantum dot embedded in a photonic crystal waveguide, and can also be programmed by controlling the detuning between the photons and the quantum dot. The authors showcase their system with a quantum simulation of the anharmonic dynamics of H$_2$O molecules.

Another experiment was reported in~\cite{yu2026}. There, the authors present a modular architecture, where linear and nonlinear optics are implemented in distinct tunable units which can be integrated to perform several photonic tasks. The authors benchmark their device by showing how to prepare certain non-Gaussian states, by performing Gaussian boson sampling over 100 temporal modes and by performing proof-of-principle quantum simulations of the Bose--Hubbard model.  This device is closer, in a sense, to the model studied in~\cite{spagnolo2023nonlinear}, since the nonlinearities are implemented by a postselection gadget, as described in~\cite{costanzo2017}. 

Recent proof-of-concept demonstrations have begun the experimental exploration of the near-term nonlinear boson sampling regime. Fundamental challenges remain in implementing strong, deterministic single-photon nonlinearities. Nevertheless, these experiments have shown that intermediate platforms with weaker or probabilistic nonlinear operations can already provide opportunities in applications beyond linear optics. In particular, some quantum simulation and variational protocols may be well suited to weaker or imperfect nonlinear elements~\cite{steinbrecher2019QONN}.

\subsection{Routes to universality}
\label{sec: roadmap}
Linear boson sampling relies solely on multi-photon interference in passive linear-optical circuits to generate entangled states of photons. Because of this restriction, it is not thought to support universal quantum computation. Achieving universality requires the adaptive and nonlinear operations reviewed in sections~\ref{sec: Adaptive} and~\ref{sec: nonlinear}, which can either implement a universal gate set directly, or prepare resource states for measurement-based schemes.

The first proposed universal photonic architecture was the Knill--Laflamme--Milburn (KLM) scheme~\cite{knill2001scheme}, which follows the gate-based model, applying gates directly to photonic qubits. It showed that single photons, linear optics, photon detection and adaptive operations are sufficient for universal quantum computation. Its entangling gate, a controlled-sign gate between two photonic qubits, is built from nonlinear phase shifts. These are implemented probabilistically as a measurement-induced nonlinearity, by postselecting on specific detection outcomes of ancilla photons, similarly to the nonlinear gadgets discussed in \cref{sec: nonlinear-complexity}. However, making the gate near-deterministic requires large entangled ancilla states, so the scheme is impractical.

Most modern photonic quantum computing architectures instead adopt a measurement-based approach, in which small resource states are prepared, entangled and measured to carry out the computation. This keeps the optical circuit depth small, limiting the loss experienced by each photon~\cite{bartolucci_fusion-based_2023,Chan2026Practical,ostmann2026nonlinear}. In both single-photon and Gaussian approaches, preparing the resource states requires an effective nonlinearity, either induced adaptively or provided by physical nonlinear elements~\cite{bartolucci2021creationentangledphotonicstates,Pankovich2024Flexible,forbes2025}. For single-photon approaches, the entangling measurements that link these resource states are usually linear-optical and succeed only probabilistically. Unlike in the KLM scheme, these failures need not be suppressed with large ancilla states, as they can be tolerated through redundancy in the resource states and error correction~\cite{bartolucci_fusion-based_2023,bartolucci2025comparison}. For Gaussian approaches, once non-Gaussian resource states such as Gottesman--Kitaev--Preskill (GKP) states have been prepared~\cite{bourassa_blueprint_2021,larsen2025integrated}, the remaining entangling operations and measurements are Gaussian, and can therefore be implemented deterministically with linear optics and homodyne detection~\cite{gottesman2001gkp,aghaee_rad_scaling_2025}.

Resource-state generation with adaptive operations is inherently probabilistic, as it relies on detecting a specific photon pattern. To overcome this, optical multiplexing schemes run many preparation attempts in parallel, and switches triggered by the heralding signals route a successful output onwards~\cite{gimeno2015ghz,GimenoSegovia2017Relative,aghaee_rad_scaling_2025}. However, concatenating multiple stages of multiplexing can incur substantial hardware overheads and introduce additional optical loss~\cite{aghaee_rad_scaling_2025,psiquantum2025manufacturable}. Industrial efforts are now beginning to scale such schemes in both single-photon~\cite{psiquantum2025manufacturable} and Gaussian~\cite{aghaee_rad_scaling_2025} architectures.

Physical nonlinear optical elements can instead prepare resource states and implement entangling measurements deterministically, significantly reducing the need for multiplexing~\cite{thomas2022efficient,huet2025deterministic,Chan2026Practical,ostmann2026nonlinear}. To date, however, single-photon optical nonlinearities remain far less developed experimentally, owing to the challenges reviewed in \cref{sec: nonlinear-experiments}.

Universal photonic schemes are affected by the same physical errors as near-term regimes, such as loss, imperfect state preparation and photon distinguishability. Error-correcting codes aim to correct these as they occur, allowing large-scale computations to run reliably. For these codes to be effective, physical errors, chiefly loss, must fall below a threshold that current hardware does not yet reach~\cite{aghaee_rad_scaling_2025,psiquantum2025manufacturable}. Useful fault-tolerant machines are also expected to require on the order of millions of physical qubits~\cite{psiquantum2025manufacturable}, so they remain a longer-term prospect. Adaptive and nonlinear boson sampling nonetheless form a natural intermediate step on this path, as they rely on the same components, whose improvement advances both near-term and universal schemes at once.

\section{Perspectives}
\label{sec:lessons}
In this section we first draw together the lessons of linear boson sampling experiments, theory and applications. We then turn to the emerging paradigms of nonlinear and adaptive boson sampling, and discuss what would be needed for these near-term architectures to prove useful in their own right, not only as stepping stones towards large-scale universal photonic quantum computers.

\subsection{Lessons from linear boson sampling}

The symbiotic relationship between experimental progress and classical simulation techniques has been central to the development of boson sampling. Early claims of quantum advantage, beginning with Jiuzhang 1.0, motivated the development of increasingly sophisticated classical simulation algorithms, and techniques to exploit experimental imperfections and restrictions in circuit architecture. Subsequent advantage experiments in the Jiuzhang series~\cite{Jiuzhang2, Jiuzhang3, liu2026gaussian} and Borealis~\cite{madsen2022quantum} were designed with these classical methods in mind, driving improvements in photon detection, circuit connectivity, state preparation, and loss. This progression has culminated in Jiuzhang 4.0~\cite{liu2026gaussian}, whose hybrid space-time architecture has so far resisted the classical simulation methods that challenged earlier experiments. Continuing competition has repeatedly redrawn the boundaries of quantum advantage, while strengthening the credibility of successive claims precisely because they have had to survive a large body of classical simulation work acting as an adversary.

Another critical lesson comes from the distinction between the hardness of sampling and the computational complexity of applications using these samples. While the hardness of the sampling task itself is well supported, it has proved challenging to carry this over to applications, which typically rely on coarser quantities derived from the samples, such as observable estimates or aggregated outputs. This distinction has become particularly apparent in chemistry and graph theory, where initial promise from the identification of relevant tasks natural to boson sampling was dampened by the subsequent development of quantum-inspired classical algorithms. The development of useful algorithms requires more than the identification of a mathematical connection to a hard sampling problem: the particular task at hand must be established to be beyond the scope of efficient classical methods.

Opportunities nevertheless remain for applications exploiting the distinctive capabilities of photonic hardware. Polynomial speedups could provide a route to demonstrating practical utility with near-term quantum systems, even in the absence of an exponential separation in computational complexity, and photonic platforms are particularly well-suited to them, due to high clock speeds and large mode counts. Variational quantum algorithms have emerged as a promising direction for such speedups. As we review in \cref{sec:machine-learning}, photonic quantum circuits are efficiently trainable for several relevant observables, with the potential for a polynomial advantage over classical simulation methods~\cite{monbroussou2026classical,makarovskiy2026trainability}. Furthermore, unlike for most matter-based platforms, the natural noise mechanism of loss in photonic systems does not necessarily suppress trainability. A major challenge remains in identifying problem instances with a potential for a performance improvement over classical methods, and demonstrating this against competitive classical algorithms and hardware.

Linear photonics has therefore reached a turning point: experiments have made increasingly strong claims of quantum advantage in sampling tasks, but the development of practical applications has been uneven, with promising emerging directions alongside earlier proposals that classical methods have overtaken. Photonic systems now operate at scales arguably exceeding classical capabilities: making them useful is now a central question. An important open question is whether applications without exponential quantum speedups can deliver meaningful computational advantages. Answering this will require application development guided by both the capabilities of photonic hardware and the classical algorithms against which its performance must be benchmarked.

\subsection{Beyond linear boson sampling}

Photonic systems follow a distinct near-term computational roadmap from other quantum computing platforms, largely because, unlike matter-based qubits, photons do not directly interact. While interference alone has allowed boson sampling experiments to scale to thousands of optical modes, implementing the operations and resource state preparation required for universal quantum computation remains considerably more challenging.

A critical step in the move from near-term regimes to universal platforms is the adoption of adaptive feedforward operations or the integration of nonlinear optical components, either of which provides a route towards universal quantum computation (\cref{sec: roadmap}). Before such architectures are demonstrated, however, nonlinear and adaptive boson sampling offer an achievable intermediate regime, much as linear boson sampling has done to date. 

Their experimental implementation nevertheless remains challenging. Some of the properties that make photonics attractive -- fast clock speeds and weakly interacting photons -- are also what make these components difficult to implement: adaptive operations require measurement-conditioned reconfigurations on nanosecond timescales, while nonlinear elements require media capable of facilitating sufficiently strong photon--photon interactions without distorting the photons' wavepackets. Nevertheless, recent proof-of-principle demonstrations of the integration of adaptive and nonlinear photonic operations have begun to establish the experimental feasibility of these intermediate regimes.

A key question is whether the intermediate computational capabilities of these models can support useful applications beyond those accessible to linear boson sampling, without requiring the full capabilities of universal fault-tolerant quantum computation. Initial exploration has already broadened the range of proposed applications, including simulations of anharmonic molecular dynamics using nonlinear elements~\cite{nielsen2025} and convolutional neural network implementations using adaptive state injection~\cite{monbroussou_photonic_2025}. Developing applications tailored to these hardware-native computational models could provide a route to practical quantum advantage before fault tolerance is achieved. Realising this promise will, however, require application development that is mindful of the lessons of linear boson sampling: greater computational complexity of the underlying sampling task does not necessarily translate into advantage for the applications built upon it. Establishing the utility of these emerging paradigms must be supported by evidence of applications beyond the capabilities of competitive classical methods.

\section{Conclusion}

With large-scale fault-tolerant quantum computers still some years away, photonic platforms have offered a near-term route both to demonstrating quantum advantage and to exploring early applications of quantum processors. In little over a decade, boson sampling has progressed from proposals motivated by complexity theory~\cite{aaronson2011computational,hamilton2017} to large-scale experiments detecting thousands of photons across thousands of modes, with compelling claims of quantum advantage~\cite{liu2026gaussian}. In this review, we have traced this transition from theory to experimental architecture, and the ongoing interplay between improved classical simulation and verification methods on one side and ever-larger experiments on the other, which has repeatedly redrawn the boundary of quantum advantage. We have also reviewed proposed applications of boson sampling, highlighting both areas that are ripe for further research and those where the hardness of sampling has not carried over to an advantage for the application itself.

Now, demonstrations of feedforward adaptive operations, and early work on nonlinear optical transformations, have set out a path beyond this regime. Adaptive and nonlinear extensions of boson sampling are now an active area of research, and we have outlined the early work beginning to map out both their computational complexity and their potential applications, alongside highlighting important remaining gaps. Importantly, these adaptive and nonlinear operations are also the components that universal fault-tolerant architectures require. The properties of the intermediate regimes between linear boson sampling and universality nevertheless remain largely unexplored. Exploring this intermediate regime could therefore help identify promising applications in the near term, while contributing to the longer-term development of useful photonic quantum computers.

\section*{Acknowledgements}

AM acknowledges funding from the Oxford Quantum Institute and the EPSRC QCi3 Hub (EP/Z53318X/1).

DJB acknowledges support from National Council for Scientific and Technological Development -- CNPq (Brazil) under grant 303446/2025-0 and from Carlos Chagas Filho Foundation for Research Support in the State of Rio de Janeiro (FAPERJ) for its financial support under grant E-26/204.533/2025 (315946).

UC acknowledges funding from the European Union's Horizon Europe Framework Programme (EIC Pathfinder Challenge project Veriqub) under Grant Agreement No.~101114899.

EFG acknowledges funding from the National Council for Scientific and Technological Development -- CNPq (Brazil) under grant 308292/2025-1.

LM acknowledges support from the EPSRC Quantum Advantage Pathfinder research (EP/X026167/1), and the Hub for Quantum Computing via Integrated and Interconnected Implementations (QCi3, EP/Z53318X/1) programs within the UK's National Quantum Computing Center.

SN is supported by the Agence Nationale de la Recherche through the project ANR-22-PETQ-0006 (NISQ2LSQ) of Plan France 2030.

CO acknowledges support from the Korean government through the Ministry of Science and ICT (MSIT), under grants administered by the National Research Foundation of Korea (NRF; Nos.~RS-2024-00431768 and RS-2025-00515456) and the Institute of Information \& Communications Technology Planning \& Evaluation (IITP; Nos.~IITP-RS-2025-02283189, IITP-RS-2025-02263264, and IITP-RS-2025-25464990).

NQ acknowledges funding from the Natural Sciences and Engineering Research Council of Canada.

FS and NS acknowledge funding from the European Union's Horizon Europe research and innovation program under EPIQUE Project (Grant Agreement No.~101135288), from PNRIC `Q-SUD' (1\_16868501004\_0001741), Action 1.1.2 `Q-SUD' (1741\_QIIR112\_00051), from ICSC -- Centro Nazionale di Ricerca in High Performance Computing, Big Data and Quantum Computing, funded by European Union -- NextGenerationEU and from the PNRR MUR project PE0000023-NQSTI (Spoke 4).

HT acknowledges funding from the European Union's Horizon Europe research and innovation programme under grant agreement No.~101130384 (QUONDENSATE), the Horizon-CL4 program under the grant agreement 101135288 for EPIQUE project, the TUF-TOPIQC project part of the Trilateral Call for Quantum Innovation, co-financed by Germany, the Netherlands and by the French National Quantum Strategy (France 2030) program, and by the CIFRE grant n$^\text{o}$~2023/1746.

IAW is supported in this work by UK Research and Innovation through the QCi3 Hub (EP/Z53318X/1 and UKRI4520).

AEJ and WRC are employed by ORCA Computing, which develops and commercialises photonic quantum computers. AM was formerly employed by ORCA Computing, and IAW is a director and co-founder of ORCA Computing. HT is affiliated with Quandela, which develops and commercialises photonic quantum computers. LM is affiliated with Terra Quantum, and RGP with Phasecraft, both of which develop and commercialise quantum algorithms.

\section*{Data availability statement}

No new data were created or analysed in this study.

\bibliographystyle{unsrtnat}
\bibliography{bibliography}
\end{document}